\documentclass[11pt]{article}

\usepackage[margin=1in]{geometry}
\usepackage{amsmath,amssymb,amsthm}
\usepackage{physics}
\usepackage{mathtools}
\usepackage{hyperref}
\usepackage{algorithm}
\usepackage{algpseudocode}
\usepackage{color}
\usepackage{graphicx}
\usepackage{xcolor}
\usepackage{todonotes}
\usepackage[normalem]{ulem} % Provides \sout
\usepackage{amssymb} % Provides \square and \boxtimes
\usepackage{xparse}
\usepackage{subcaption}
\usepackage{booktabs}
\usepackage{comment}
\usepackage{authblk}
\usepackage{cite}

\theoremstyle{plain}
\newtheorem{proposition}{Proposition}
\newtheorem{corollary}{Corollary}
\newtheorem{lemma}{Lemma}
\theoremstyle{definition}
\newtheorem{definition}{Definition}
\theoremstyle{remark}

\title{Compression of 2D quantum circuits with belief propagation}

\author[1, 2]{Sean Casey\thanks{sean.casey@ibm.com}}
\author[1]{Niall F. Robertson}
\affil[1]{IBM Research, Trinity Business School, 182 Pearse Street, Dublin 2, D02 F6N2, Ireland}
\affil[2]{School of Mathematics, Hamilton Mathematics Institute, Trinity College Dublin, Dublin, Ireland}

\date{}

\begin{document}
\maketitle

\begin{abstract}
Variational compression with matrix product operators (MPOs) is an established way to reduce depth in one-dimensional (1D) quantum circuits, 
but quasi-1D methods do not carry over at scale in two-dimensional (2D) circuits. 
To allow variational compression to take full advantage of the 2D connectivity in existing quantum hardware, we introduce a method that uses tensor network operators (TNOs) -- higher-dimensional generalisations of MPOs -- to create a general bridge from the existing 1D algorithms to 2D circuit compression.
We use belief propagation (BP) to approximate the contractions and introduce a number of techniques to create a scalable algorithm for computing the relevant cost function and its gradient efficiently. These techniques are amalgamated into a single ``BP cost-and-gradient oracle'' that can be applied with a variety of optimisation algorithms developed and analysed in the 1D circuit compression literature. We demonstrate the algorithm by achieving significant compression of the time evolution of the Ising and XXZ models on a $10\times 10$ square grid.
\end{abstract}

% =====================================================================
\section{Introduction}
\label{sec:intro}
The implementation of quantum circuits requires a tradeoff between algorithmic sophistication and increasing hardware noise with circuit depth. As a result, many techniques to compress deep quantum circuits to shallower counterparts with high fidelity have been proposed \cite{Khatri2019,Lin2021,Mizuta2022,Tepaske2023,Kotil2024, Mansuroglu2023}. In this work, we focus on compression algorithms using techniques based on another powerful classical simulation framework -- higher-dimensional tensor networks. Previous work on tensor network based circuit compression algorithms has been of two types: (i) state compression algorithms \cite{Ran2020,Rudolph2024, robertson2025approximate} and (ii) unitary compression algorithms \cite{McKeever2023,Causer2024,Gibbs2025,Le2025,Le2026}. In case (i), one typically considers the first few layers of a quantum circuit that have sufficiently low entanglement that they can be stored classically as a Matrix Product State (MPS) \cite{Vidal2003,PerezGarcia2007,Schollwock2011}. 
Classical optimisation techniques then provide a framework to find a shorter depth quantum circuit that generates close to the same quantum state as these first few layers. In case (ii), one considers a circuit with a repeating structure such as a Trotterised unitary \cite{Lloyd1996,Trotter1959,Suzuki1991}. It may be possible to store the operator of a number of Trotter steps classically, e.g. as a Matrix Product Operator (MPO) \cite{Verstraete2004MPDO,Pirvu2010}, while the full circuit with multiple applications of those Trotter steps may be hard to simulate classically. Therefore, a successful strategy for circuit compression in general is to optimise the gates of a shallow depth circuit to minimise the error between the shallow version and a deeper, more accurate representation of the operator. Repeated applications of this compressed unitary thus represent the full circuit, beyond classical simulation capabilities, and the optimisation procedure only has to be run once. In this work we focus on case (ii).

Previous work for both state and unitary compression with tensor networks has been largely limited to one-dimensional (1D) tensor networks, i.e. Matrix Product States and Operators. 
Recent work on state preparation has explored two-dimensional (2D) approaches~\cite{Szoldra2026, Lukin2026}. Most closely related to the problem addressed in this work is a 2D unitary compression algorithm based on Pauli propagation~\cite{DAnna2025}. 
In principle, one can still use MPS and MPOs to simulate and compress 2D quantum circuits \cite{Zhang2024,Gibbs2025}, but doing so requires an ``unrolling'' of the 2D system onto a 1D chain, leading to the introduction of long-range interactions and thus a prohibitively large bond dimension as one scales the system size. This issue is avoided if the quantum circuit and the tensor network representing it have a matching topology -- the relevant object thus being a higher-dimensional analogue of Matrix Product States, which we refer to as Tensor Network States (TNS), also known as PEPS \cite{Verstraete2004PEPS,Orus2014,Cirac2021}. Contracting tensor network states exactly is computationally infeasible in general \cite{Schuch2007,Haferkamp2020}. Furthermore, unlike MPS, a higher-dimensional TNS with loops does not have a canonical form which allows for a controlled and optimal truncation procedure. However, recent years have seen extraordinary progress in the development of techniques to handle 2D TNS \cite{Guo2023,Rudolph2026,Midha2025,Gray2026,Tindall2026GBP}. In particular, techniques based on belief propagation have led to efficient algorithms to update, truncate and contract both Tensor Network States and Tensor Network Operators \cite{Alkabetz2021,Tindall2023,Tindall2024}.

\begin{figure}[t]
    \centering
    \includegraphics[width=\linewidth]{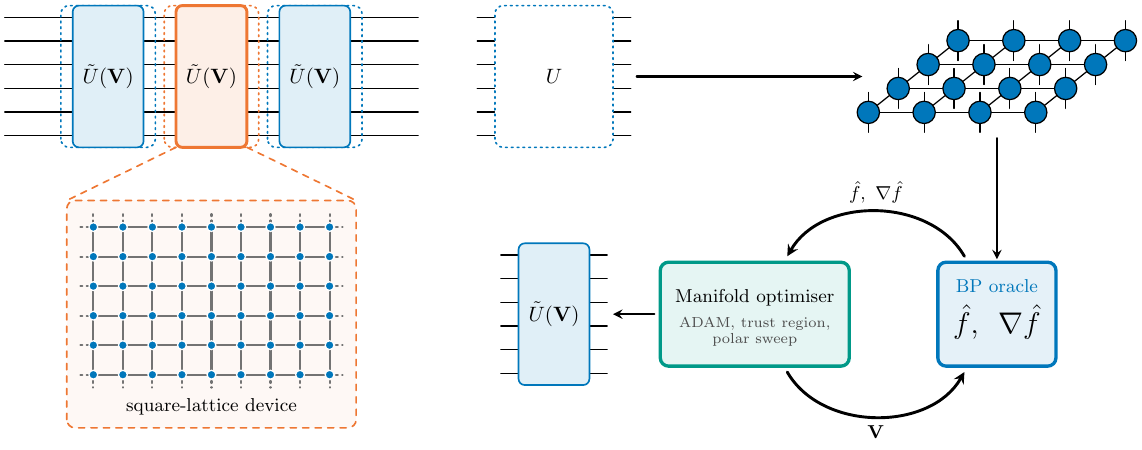}
    \caption{2D circuit compression. A long evolution is a sequence of compressed blocks $\tilde U(\mathbf V)$. The wider dotted outline around each block marks the deeper block it replaces. Each block (highlighted) is a shallow circuit of two-qubit gates on the nearest-neighbour couplers of
    a square-lattice device. To optimise it, the block is stored as a tensor network operator (TNO) on the lattice (top right), and
    the BP oracle returns the cost $\hat f$ and its gradient $\nabla \hat f$ (bottom right), to feed into a manifold optimiser.}
    \label{fig:compression}
\end{figure}

In this work, we apply these 2D tensor network techniques to develop a subroutine that acts as a bridge from the 1D tensor network based circuit compression algorithms to 2D. This is particularly suitable for compressing Trotterised unitaries whose circuits have a repeating structure -- see Fig.~\ref{fig:compression}, but the repeating structure is not required. The algorithm relies on a number of observations and developments in the context of belief propagation for two-dimensional tensor networks which we describe in detail in the main text and briefly outline here. First, we show that the cost function which governs the distance between the target and circuit ansatz has a particularly favourable property which allows for the feasibility of our method; the cost function can be approximated by the contraction of a 2D tensor network with belief propagation (BP) \cite{Pearl1988, Alkabetz2021}. BP relies on the approximation that the environment of any given node is given by its incoming ``message tensors'', and one of the challenges that this introduces is that the cost function no longer depends linearly on each gate. This makes it seem more difficult to compute the gradient of the cost function with respect to each gate.
However, we use the fact that at a BP fixed point, the derivative of the cost function with respect to the message tensors vanishes, a tensor network version of the stationarity of the Bethe free energy at BP fixed points~\cite{Yedidia2005,Tindall2026FreeEnergy} (Proposition~\ref{prop:gradient}). Second, the circuit to be optimised is made up of several layers of general two-qubit unitary gates. Naively, one might expect that each gradient component requires the message tensors to be fully reconverged. However, we show this is not the case and introduce a method called ``fixed-point cycling'' which, combined with the first identification, allows for a single run of the full message tensor convergence algorithm to be sufficient for the gradient components of every gate in the circuit (Proposition~\ref{prop:cycling}).

% =====================================================================
\section{Problem setup and background}
\label{sec:setup}
\subsection{Circuit error and cost function}
\label{sec:cost}
Let $\Lambda = (\mathcal V, \mathcal E)$ be a connected graph of $n = |\mathcal V|$ qubits, where $\mathcal V$ is the set of vertices and $\mathcal E$ is the set of edges. A circuit is an ordered list of two-qubit gates acting on edges of $\Lambda$. A \emph{layer} is a set of two-qubit gates acting on a matching of
edges of $\Lambda$, so that the gates within a layer act on disjoint qubits. The ansatz is a circuit of $L$ layers,
\begin{equation}
    \tilde U(\mathbf{V}) = \tilde U_L(\mathbf{V})\dots \tilde U_1(\mathbf{V}), \qquad \mathbf{V} = (V_1, \dots, V_N) \in \mathcal{U}(4)^{\times N},
\end{equation}
where $N$ is the total number of gates.
Every gate is a general two-qubit unitary. The rest of this work focuses on a 2D square lattice but the algorithm can be generalised to other graphs.

We want the circuit $\tilde U(\mathbf V)$ closest to a target unitary $U$ in the Frobenius norm $\lVert A \rVert_F = \sqrt{\Tr(A^\dagger A)}$, up to a global phase.
Since $\lVert U \rVert_F^2 = \lVert \tilde U\rVert_F^2 = 2^n$, the error, the trace overlap and the cost function are related by
\begin{align}
    \epsilon(\mathbf V)^2 &= \min_\phi \frac{\lVert e^{i\phi}\tilde U(\mathbf V) - U \rVert_F^2}{\lVert U \rVert_F^2} = 2 - \frac{2\,|T(\mathbf V)|}{2^n}, \qquad
    T(\mathbf V) = \Tr\!\left(\tilde U^\dagger(\mathbf V)\, U\right), \label{eq: phase removed error}\\
    f(\mathbf V) &= -\log\frac{|T(\mathbf V)|^2}{4^n}.
    \label{eq:cost-function}
\end{align}
Minimising over the phase $\phi$ replaces $\Re\, T$ by $|T|$, since a global phase has no physical effect.\footnote{The global phase can be recovered in post-processing if required.}
The $\log$ in the cost is included to prevent numerical instability in the ratio of very large values at points far from the optimum. The cost is a monotone function of the error,
$f = -2\log(1 - \epsilon^2/2)$, so the two share their minimiser. We quote $\epsilon$ in the results and minimise $f$.

The main challenge of extending the existing 1D methods to a 2D native algorithm is evaluating the cost function above. 
It is prohibitively expensive to compute exactly, so we approximate it using BP, outlined in the following subsection.

\subsection{BP for the cost function}
\label{sec:bp}

\begin{figure}[H]
    \centering
    \includegraphics[width=0.75\linewidth]{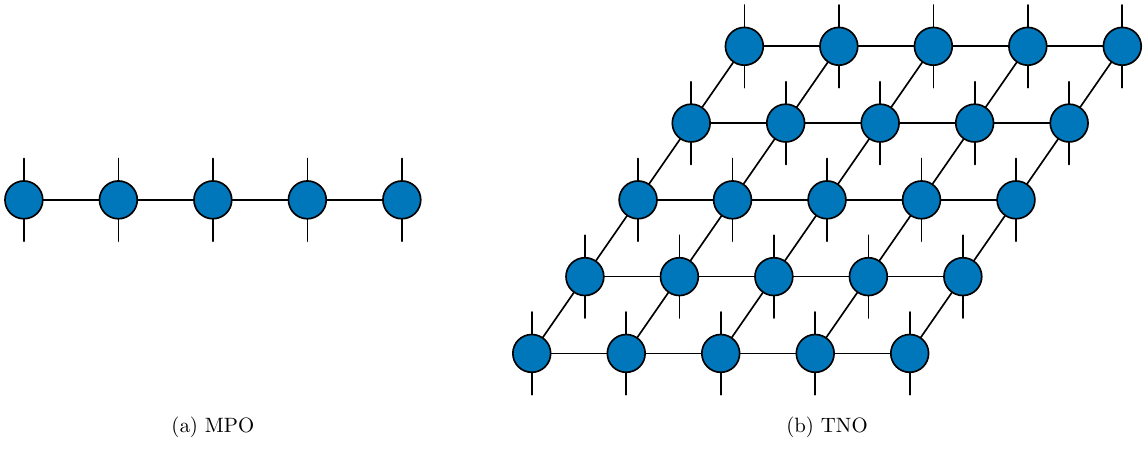}
    \caption{(a) A matrix product operator (MPO) on five sites. (b) A tensor network operator (TNO) on a
    $5\times 5$ square grid. Each circle is a tensor. The vertical legs are its input (below) and output (above), and
    the lines between tensors are bonds.}
    \label{fig:mpo-vs-TNO}
\end{figure}

In 1D, operators with limited entanglement are stored efficiently as MPOs~\cite{Pirvu2010,Schollwock2011}, but on a 2D lattice
mapped to a chain, some gates become long range, and the truncation error accumulates quickly. A TNO instead has one tensor per site of $\Lambda$ and
one bond per edge (Fig.~\ref{fig:mpo-vs-TNO}).

\begin{figure}[H]
    \centering
    \includegraphics[width=\linewidth]{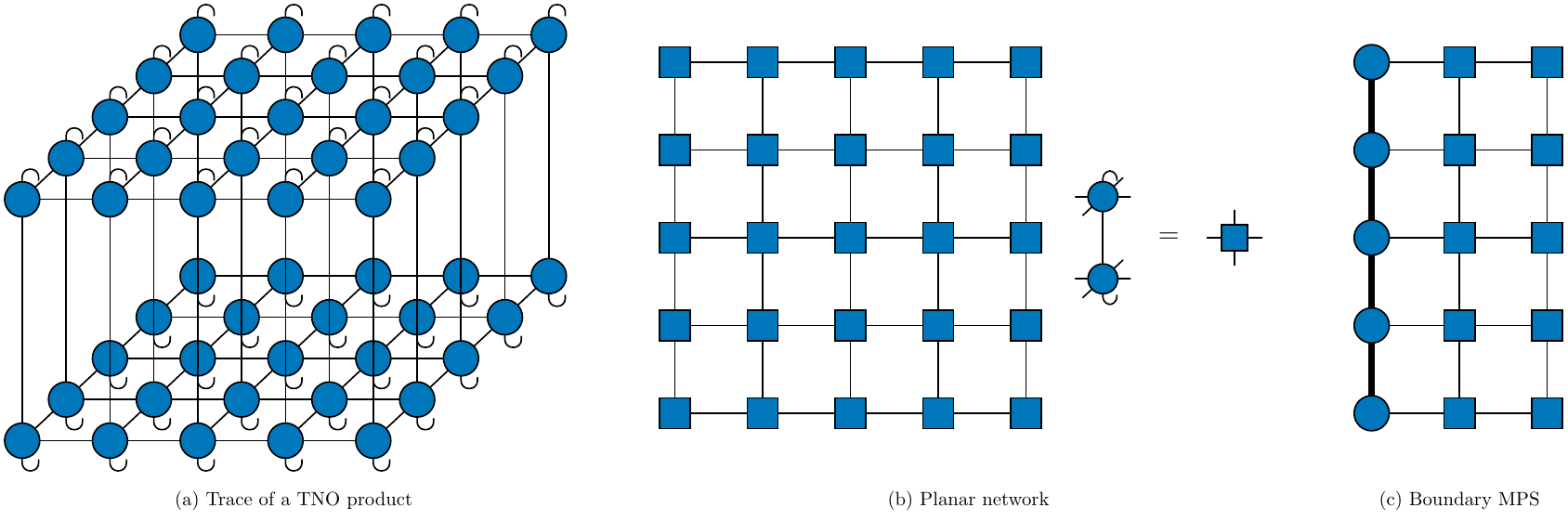}
    \caption{The trace of a product of two TNOs (left) is a planar network with one tensor $A_v$ per site (middle). Contracting it exactly,
    or with a boundary MPS (right), costs a time exponential in the width of the lattice in general.}
    \label{fig:trace-is-hard}
\end{figure}

Both $U$ and $\tilde U$ are TNOs on $\Lambda$, built by applying the gates
layer by layer to the identity and truncating every bond using BP-gauged environments~\cite{Tindall2023} to bond dimension $\chi$ after each gate~\cite{Jiang2008,Tindall2024}. 
We need to evaluate $\Tr (\tilde U^\dagger U)$. This trace
is a planar network of tensors $\{A_v\}$ on $\Lambda$, one per site, and unlike for MPOs, contracting it exactly is computationally infeasible at scale in general (Fig.~\ref{fig:trace-is-hard}). Note that in all figures, curled tensor legs indicate that they are traced over.

\begin{figure}[H]
    \centering
    \includegraphics[width=\linewidth]{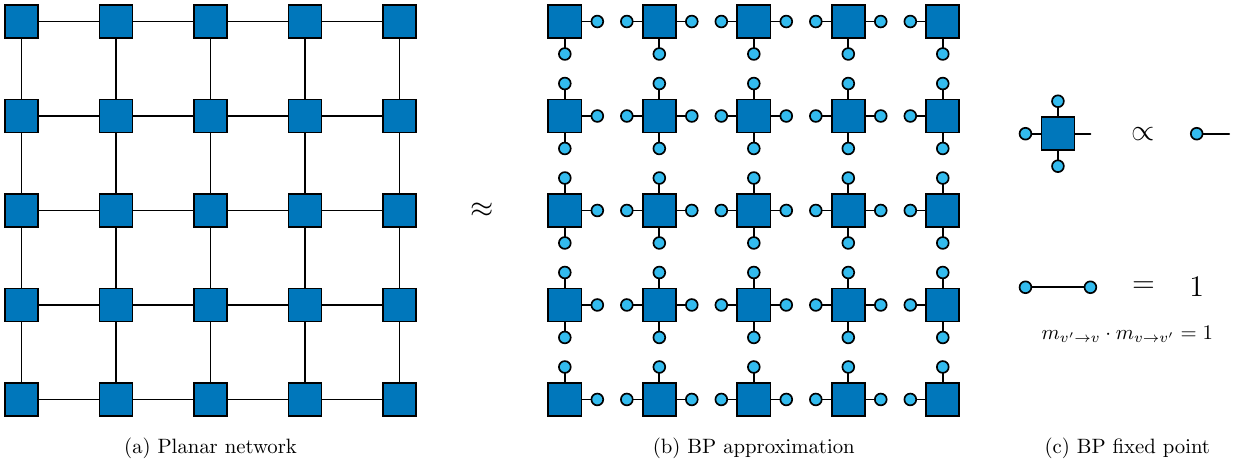}
    \caption{BP replaces the planar network by tensors and messages on each edge. The messages satisfy the fixed-point
    equation~\eqref{eq:bp-fixed-point}, and the Bethe estimate~\eqref{eq: Bethe free energy approx} divides by the overlap
    $m_{v' \to v}\cdot m_{v\to v'}$ to normalise the scale of the two messages on each edge.}
    \label{fig:bp}
\end{figure}

BP~\cite{Alkabetz2021} assigns two directed messages $m_{v\to v'}$ and $m_{v' \to v}$ to each edge $(v, v') \in \mathcal E$, and the BP fixed point is the set of 
messages that satisfy the following consistency condition:
\begin{equation}
    \Big(\prod_{v' \in \mathcal N_v \setminus u} m_{v' \rightarrow v} \Big) A_v \propto m_{v\rightarrow u} \qquad \text{for every edge } (v, u),
    \label{eq:bp-fixed-point}
\end{equation}
where $\mathcal N_v$ is the set of neighbours of $v$. That is, contracting a network tensor with all incoming messages except the one on a particular edge gives a tensor proportional to the outgoing message on that edge. This fixed-point equation is generally solved by initialising the messages uniformly and iterating 
sequentially by replacing each message in turn by the message consistent with its neighbours until the messages stabilise to a fixed point.
 At the fixed point the Bethe estimate of the contraction~\cite{Bethe1935,Yedidia2005} is
\begin{equation}
    \hat T = \mathcal T(\{A_v\}, \{m_{v\rightarrow v'}\}) = \frac{\prod_{v} \big(\prod_{v'\in \mathcal N_v} m_{v' \rightarrow v} \big) A_v}{\prod_{(v,v') \in \mathcal E} m_{v' \rightarrow v} \cdot m_{v \rightarrow v'}}, \label{eq: Bethe free energy approx}
\end{equation}
where $\mathcal T$ is the explicit BP contraction map which is exact on trees and an approximation on loopy networks~\cite{Chertkov2006,Evenbly2026} (Fig.~\ref{fig:bp}).

Given $\hat T$, we define the BP approximation to the cost function
\begin{equation}
    \hat f(\mathbf V) = - \log \frac{|\hat T(\mathbf V)|^2}{4^n}.
\end{equation}

\subsection{Layer splitting}
\label{sec:layer-split}

\begin{figure}[H]
    \centering
    \includegraphics[width=0.85\linewidth]{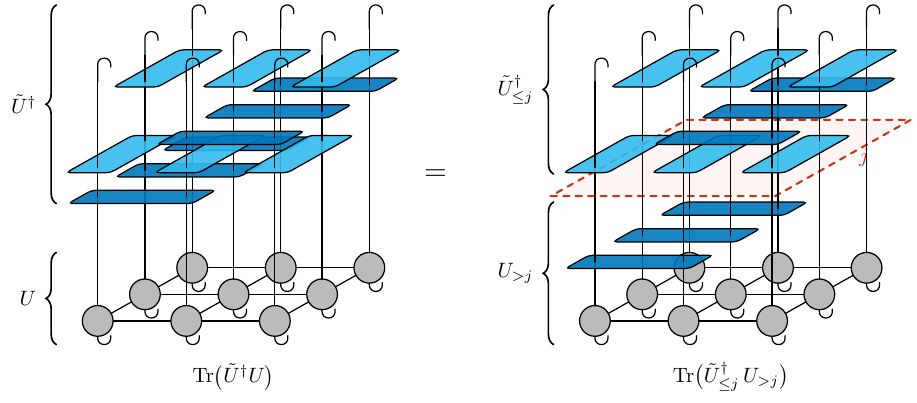}
    \caption{The layer split~\eqref{eq:trace-split}. Left: the trace network of $\Tr(\tilde U^\dagger U)$. The target $U$ is a
    TNO (grey) and the ansatz $\tilde U^\dagger = \tilde U_1^\dagger \cdots \tilde U_L^\dagger$ is a circuit of two-qubit gates
    (blue) on the qubit wires above it, with $\tilde U_L^\dagger$ next to $U$. The curled legs at the top and bottom are joined by the trace.
    Right: the same network, cut at layer $j$ (red dashed plane). The layers below the cut are absorbed into the target side,
    $U_{>j} = \tilde U_{j+1}^\dagger \cdots \tilde U_L^\dagger\, U$, and the layers above it form the ansatz side $\tilde U_{\le j}^\dagger$.
    Moving the cut changes which gates are on each side, but not the value of the trace.}
    \label{fig:layer-split}
\end{figure}

The trace can be split at any layer. Let $\tilde U_{\le j} := \tilde U_j \cdots \tilde U_1$ be the first $j$ layers of the ansatz, and
$U_{>j} = \tilde U_{j+1}^\dagger \cdots \tilde U_L^\dagger\, U$ the target with the conjugate transpose of the last $L - j$ layers of the ansatz applied. Then
\begin{equation}
    T(\mathbf V) = \Tr\!\left(\tilde U_{\le j}^\dagger\, U_{>j}\right), \qquad j = 0, \dots, L,
    \label{eq:trace-split}
\end{equation}
with $\tilde U_{\le 0} = \mathbb I$ and $U_{>L} = U$ (Fig.~\ref{fig:layer-split}). Moving from $j$ to $j - 1$ moves the layer $\tilde U_j$ from the
ansatz side to the target side, $U_{>j-1} = \tilde U_j^\dagger U_{>j}$. 
Note that we are just restating the trace equation with a particular emphasis on how the product is 
factorised by defining $\tilde U_{\le j}$ and $U_{>j}$, but everything in Section~\ref{sec:oracle} is built on this identity.

% =====================================================================
\section{Algorithm}
\label{sec:oracle}

Implementing many existing manifold optimisation methods needs only the map $\mathbf V \mapsto (\hat f, \nabla \hat f)$, where the hat marks the BP approximation 
and $\nabla \hat f$ is the Euclidean gradient of $\hat f$.

\begin{center}
\fbox{\begin{minipage}{0.92\linewidth}
\begin{definition}[BP cost-and-gradient oracle]
\label{def:oracle}
Given the gates $\mathbf V$ and the target $U$ as a TNO, the oracle returns the BP estimate $\hat f(\mathbf V)$ of the cost~\eqref{eq:cost-function}
and its Euclidean gradient $\nabla \hat f(\mathbf V) \in (\mathbb C^{4\times 4})^{\times N}$.
It is computed by Algorithm~\ref{alg:oracle}.
\end{definition}
\end{minipage}}
\end{center}

\noindent The algorithm has two parts: a BP oracle that returns $(\hat f,\nabla\hat f)$ (Sections~\ref{sec:gradient}--\ref{sec:cost-of-oracle}), and standard manifold optimisers
that use only that oracle (Section~\ref{sec:cost-of-oracle}, Appendix~\ref{app:optimisers}). The cost function follows immediately from the BP approximation of the 
trace network; however, the gradient is more involved. In the following we show that differentiating the fixed point is easier than it looks, and one fixed point can be used for the gradient components of every gate in the circuit.

\begin{table}[H]
    \centering
    \begin{tabular}{lll}
        \toprule
        symbol & meaning & defined in \\
        \midrule
        $n, N, L$ & number of qubits, gates and layers & \S\ref{sec:cost} \\
        $V_i$ & gate $i$, a $4\times 4$ unitary & \S\ref{sec:cost} \\
        $\tilde U_{\le j}$ & first $j$ layers of the ansatz, a TNO & \S\ref{sec:layer-split} \\
        $U_{>j}$ & target with the last $L - j$ layers of the ansatz undone, a TNO & \S\ref{sec:layer-split} \\
        $T$, $\hat T$ & trace overlap~\eqref{eq: phase removed error}, its BP estimate & \S\ref{sec:cost}, \S\ref{sec:bp} \\
        $f$, $\hat f$ & cost~\eqref{eq:cost-function}, its BP estimate & \S\ref{sec:cost}, \S\ref{sec:bp} \\
        $m$, $m_\star$ & BP messages, messages at a fixed point & \S\ref{sec:bp}, \S\ref{sec:gradient} \\
        $E_i$, $\hat E_i$ & environment of gate $i$, and its BP estimate & \S\ref{sec:gradient} \\
        $R_i$, $\hat R_i$ & reduced operator~\eqref{eq:reduced-operator}, and its BP estimate & \S\ref{sec:gradient} \\
        $\chi$ & maximum TNO bond dimension & \S\ref{sec:bp} \\
        \bottomrule
    \end{tabular}
    \caption{Notation used in the paper.}
    \label{tab:notation}
\end{table}

\subsection{The gradient at a BP fixed point}
\label{sec:gradient}

\begin{figure}[H]
    \centering
    \includegraphics[width=0.85\linewidth]{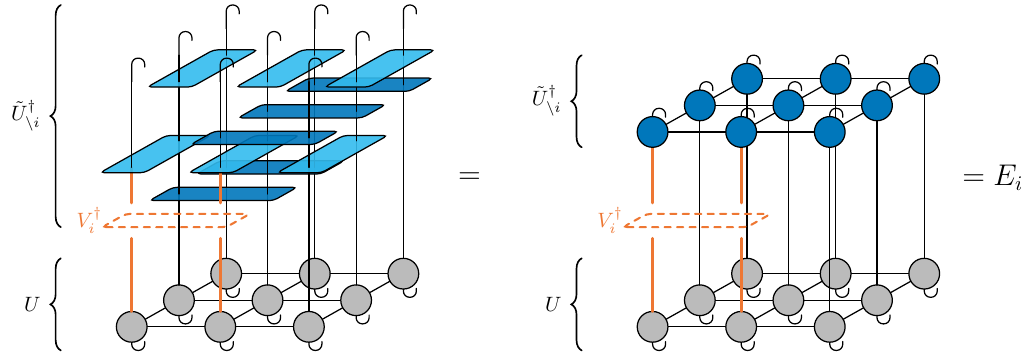}
    \caption{The exact environment $E_i = \mathrm d T / \mathrm d \bar V_i$. Left: the trace network of Fig.~\ref{fig:layer-split} with the gate
    $V_i^\dagger$ next to $U$ removed (dashed orange). Its four legs (orange) are left open. Right: the remaining gates, $\tilde U_{\setminus i}^\dagger$,
    contracted into a second TNO. The environment is then the trace of two TNOs with four open legs, a planar network as hard to contract exactly
    as the trace itself (Fig.~\ref{fig:trace-is-hard}).}
    \label{fig:exact-gradient}
\end{figure}

We treat $V_i$ and $\bar V_i$ as independent (Wirtinger) variables. Since $T$ depends on $V_i$ only through
$V_i^\dagger$, the Euclidean gradient of a real cost is $[\nabla f]_i = 2\,\mathrm d f/\mathrm d\bar V_i$, so
\begin{equation}
    [\nabla f]_i = -\frac{2E_i}{T}, \qquad E_i := \frac{\mathrm d T}{\mathrm d \bar V_i}.
    \label{eq:exact-grad}
\end{equation}
The environment $E_i$ is the trace network with $V_i^\dagger$ removed and its four legs left open. Computing it exactly is
as hard as computing the trace itself (Fig.~\ref{fig:exact-gradient}).

\paragraph{Differentiating the approximation, not approximating the derivative.}
The optimiser never sees $f$, only its BP estimate $\hat f$. It therefore needs the exact gradient of $\hat f$, not a BP
approximation of $\nabla f$. The exact gradient $-\nabla\hat f$ is not reliant on a secondary BP approximation, and the trust-region model of
Appendix~\ref{sec:second-order} needs a gradient that belongs to its cost. The challenge is that the estimate
$\hat T = \mathcal T(\{A_v(\mathbf V)\}, m_\star(\mathbf V))$ depends on $V_i$ explicitly through the tensors $A_v$, \emph{and}
implicitly through the fixed-point messages $m_\star$. By the chain rule,
\begin{equation}
    \frac{\mathrm d \hat T}{\mathrm d \bar V_i}
    = \underbrace{\frac{\partial \mathcal T}{\partial \bar V_i}\bigg|_{m = m_\star}}_{\text{messages held fixed}}
    \;+\; \underbrace{\sum_k \frac{\partial \mathcal T}{\partial m_k}\bigg|_{m = m_\star}\,\frac{\mathrm d m_{\star,k}}{\mathrm d \bar V_i}}_{\text{response of the fixed point}} .
    \label{eq:prop1-chain}
\end{equation}
The second term needs the response of every message to every gate. That means differentiating through the
fixed point~\eqref{eq:bp-fixed-point} or taking finite differences, at 32 BP runs per gate. Fortunately, the variation with respect to the fixed point messages vanishes:

\begin{proposition}[Gradient at a BP fixed point]
\label{prop:gradient}
Let $m_\star(\mathbf V)$ be a BP fixed point of the trace network that is differentiable in $\mathbf V$, with $\hat T \neq 0$. Then
\begin{equation}
    \frac{\mathrm d \hat T}{\mathrm d \bar V_i} = \frac{\partial \mathcal T}{\partial \bar V_i}\bigg|_{m = m_\star} =: \hat E_i,
    \qquad [\nabla \hat f]_i = -\frac{2\hat E_i}{\hat T}.
    \label{eq:bp-env}
\end{equation}
\end{proposition}

\noindent The messages can therefore be held fixed for the gradient derivative. This uses the stationarity of the Bethe free
energy at BP fixed points, shown for real, positive factors~\cite{Yedidia2005}, and recently 
noted for tensor networks~\cite{Tindall2026FreeEnergy}. We provide a proof in
Appendix~\ref{app:proofs} and utilise the result in the context of this gradient oracle.

\begin{figure}[H]
    \centering
    \includegraphics[width=0.75\linewidth]{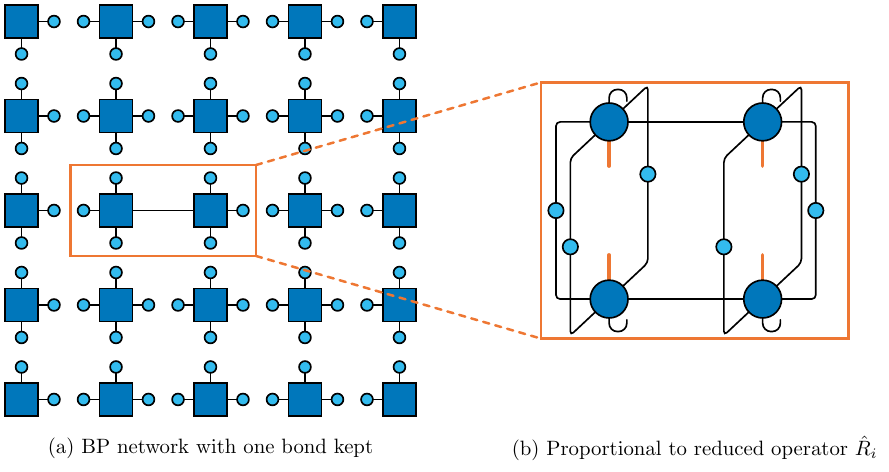}
    \caption{The calculation of the BP reduced operator $\hat R_i$ of a gate on the edge $e = (u, w)$: the tensors of $U_{>j}$ and $\tilde U_{\le j}^\dagger$ at $u$ and $w$, contracted with the
    fixed-point messages that enter from the rest of the network.}
    \label{fig:reduced-operator}
\end{figure}

By Proposition~\ref{prop:gradient}, $\hat E_i$ is the BP contraction with the messages held fixed and $V_i^\dagger$ removed.
Let $V_i$ be a gate of layer $j$ on the edge $e = (u,w)$. In the TNO $\tilde U_{\le j}$, however, $V_i$ is absorbed into the tensors at $u$ and $w$, so it cannot be removed directly.
We therefore first define the exact \emph{reduced operator} of the gate,
\begin{equation}
    R_i := \Tr_{\bar e}\!\left(U_{>j}\, \tilde U_{\le j}^\dagger\right) = E_i V_i^\dagger,
    \label{eq:reduced-operator}
\end{equation}
the $4\times 4$ matrix given by the partial trace over every qubit except the two of $e$. More importantly in this context, its BP estimate $\hat R_i$ is the two-site contraction
described in Fig.~\ref{fig:reduced-operator}, rescaled such that $\Tr\hat R_i = \hat T$. 
\noindent The BP estimate $\hat R_i$ factorises in an analogous way to the exact operator,
$\hat R_i = \hat E_i V_i^\dagger$ (Lemma~\ref{lem:edge}, Appendix~\ref{app:edge}), so using Proposition~\ref{prop:gradient}
\begin{equation}
    [\nabla \hat f(\mathbf V)]_i = -\frac{2}{\hat T}\,\hat R_i\big(V_i^\dagger\big)^{-1},
    \label{eq:bp-egrad-env}
\end{equation}
which reduces to $-2\hat R_i V_i/\hat T$ for unitary $V_i$. The general form of the inverse is needed at the non-unitary points where the
finite-difference Hessian of Appendix~\ref{sec:second-order} evaluates the gradient.

\begin{corollary}
\label{cor:layer}
The gates of one layer act on disjoint qubits and share the same network~\eqref{eq:trace-split}. All gradient components of a
layer therefore come from one BP fixed point, and can be computed in parallel.
\end{corollary}

\noindent Proposition~\ref{prop:gradient} gives an exact component of $\nabla \hat f$ up to truncation. In practice, the operators $U_{>j}$ and $\tilde U_{\le j}$ of
Section~\ref{sec:cycling} are truncated, so different layers see slightly different networks, and their gradient
components are gradients of slightly different estimates $\hat T$.

\subsection{Fixed-point cycling between layers}
\label{sec:cycling}
Section~\ref{sec:gradient} explains how to compute all gradient components within a fixed layer $j$.
Hence, Corollary~\ref{cor:layer} needs a converged fixed point on the network of~\eqref{eq:trace-split} for every layer $j = L, \dots, 1$. Converging BP in each layer from scratch would multiply the cost by $L$.
Consecutive networks, however, are almost the same network (see Fig.~\ref{fig:layer-split}).

\begin{proposition}[Cycling]
\label{prop:cycling}
If $U_{>j-1} = \tilde U_j^\dagger U_{>j}$ and $\tilde U_{\le j-1} = \tilde U_j^\dagger \tilde U_{\le j}$ are formed without truncation,
then the messages obtained by
\begin{enumerate}
    \item[$(i)$] copying all messages of layer $j$, and
    \item[$(ii)$] recomputing once the two messages on each edge that a gate of layer $j$ acts on
\end{enumerate}
are fixed-point messages for the trace network of layer $j-1$, with the same Bethe estimate.
\end{proposition}

\begin{figure}[t]
    \centering
    \includegraphics[width=\linewidth]{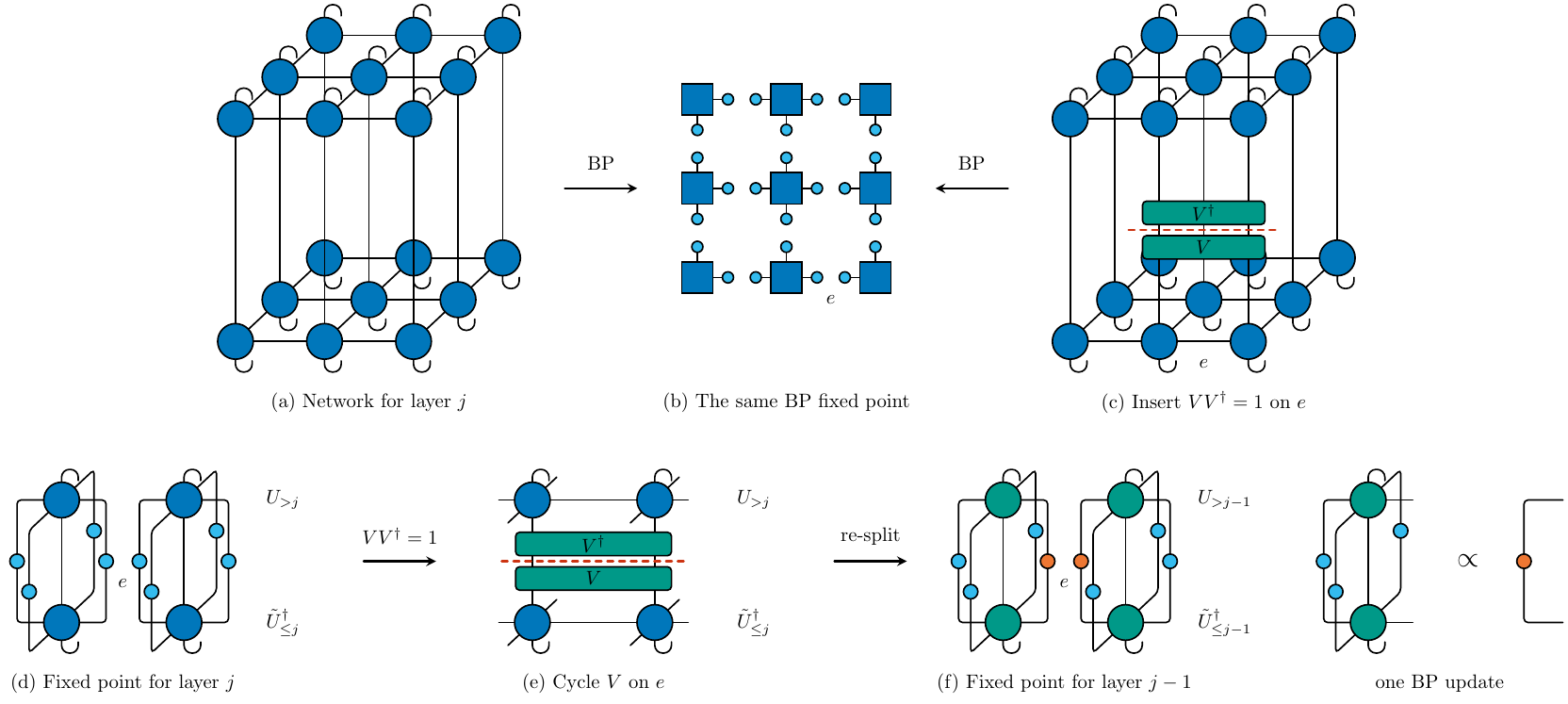}
    \caption{Graphical outline of Proposition~\ref{prop:cycling}. \textbf{Top row}, the whole network.
\textbf{(a)} The trace network of layer $j$, with $U_{>j}$ (bottom) and $\tilde U_{\le j}^\dagger$ (top).
\textbf{(b)} Its BP fixed point on the planar network, with messages (cyan) on every bond.
\textbf{(c)} Inserting $V V^\dagger = 1$ between the two TNOs on the edge $e$ of a gate $V$ of layer $j$ is equivalent to cycling the gate from bottom to top and
leaves the network unchanged, so the BP fixed point is also unchanged. The red dashed line marks where the
network is split. \textbf{Bottom row}, the edge $e = (u, w)$ alone. Each site is the pair of tensors of
the upper and lower TNO, joined by their trace leg. \textbf{(d)} The fixed point for layer $j$.
\textbf{(e)} Splitting at the dashed line and merging $V$ and $V^\dagger$ into the site tensors gives $\tilde U_{\le j-1}^\dagger = \tilde U_{\le j}^\dagger V$
and $U_{>j-1} = V^\dagger U_{>j}$. The contraction of $u$ and $w$ is unchanged. \textbf{(f)} The
messages from the rest of the network (cyan) are copied. Only the two messages on $e$ (orange) are
recomputed, each by one BP update of a new site with the copied messages that enter it from outside $e$ (right). Without truncation 
these messages are immediately at a fixed point of the new network.}
    \label{fig:cycling}
\end{figure}

\noindent Fig.~\ref{fig:cycling} outlines the argument graphically for the cycling of a single gate.

In practice both $U_{>j-1}$ and $\tilde U_{\le j-1}$ are truncated to bond dimension $\chi$. This moves the fixed point by an amount of the order of the truncation error, 
so this analytic fixed-point cycling provides a very warm start for the reconvergence of BP to
correct the truncation drift of the fixed point. Naively re-running BP initialised uniformly between each layer is less efficient 
because of the additional BP iterations, but additionally, it is possible to have multiple attractive BP fixed points with different $\hat T$ estimates. 
Therefore the additional benefit of the fixed-point cycling is that the messages are kept on the same fixed-point branch throughout the 
gradient calculation.

Combining Proposition~\ref{prop:gradient} and Proposition~\ref{prop:cycling} therefore allows us to calculate every gate's gradient component from a single initial BP fixed point and intermediate truncation clean-up updates between layers depending on the accuracy required.
\subsection{Putting the oracle together}
\label{sec:cost-of-oracle}

\begin{figure}[t]
    \centering
    \includegraphics[width=\linewidth]{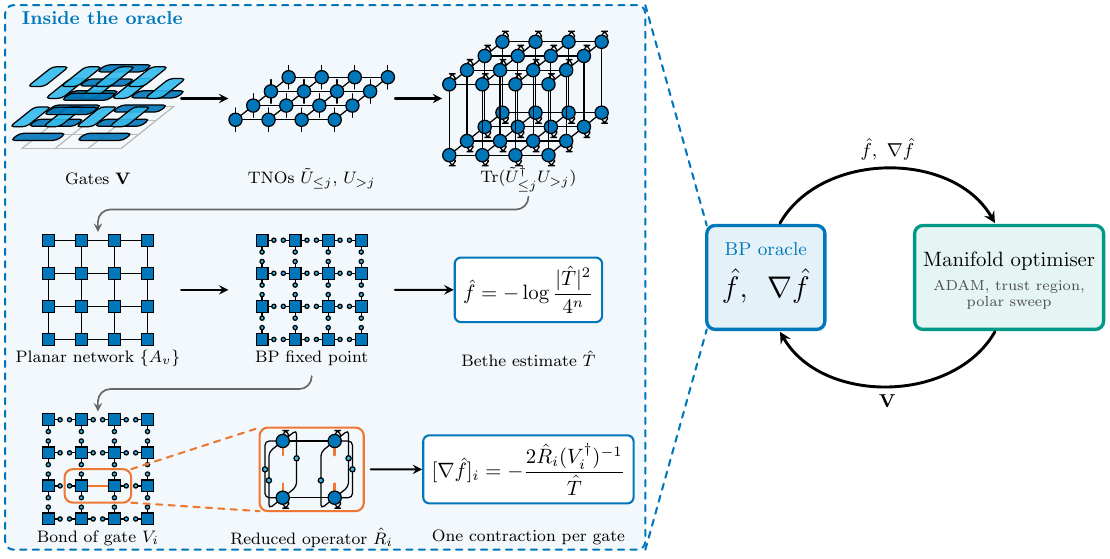}
    \caption{The BP cost-and-gradient oracle (right) returns $\hat f$ and $\nabla \hat f$ to a manifold optimiser, which returns updated gates
    $\mathbf V$. Inside the oracle (left), the gates and the target are stored as TNOs, and the trace of their product is a planar network
    (top row). BP approximates this network, and the Bethe estimate $\hat T$ gives the cost $\hat f$ (middle row). At the same fixed point, the
    two sites on the bond of gate $V_i$ and their incoming messages give the reduced operator $\hat R_i$, and hence the gradient for that gate
    (bottom row).}
    \label{fig:overview}
\end{figure}

Algorithm~\ref{alg:oracle} collects the cost-and-gradient oracle steps above into the full end-to-end process summarised in Fig.~\ref{fig:overview}. The output of $(\hat f,\nabla\hat f)$ 
is all that is needed to apply standard manifold optimisation algorithms used extensively in the 1D and quasi-1D circuit compression literature. 
At each iteration the optimiser evaluates $(\hat f,\nabla\hat f)$ at the current circuit $\mathbf V$ and uses this information to decide how to change the gates, while keeping every gate unitary, so that the circuit error decreases.
To demonstrate the flexibility that the oracle provides 
we apply it in three optimisers. The first is Riemannian ADAM~\cite{Kingma2015,Becigneul2019}, a first-order method that has been applied to quantum optimisation problems~\cite{Luchnikov2021NJP,Luchnikov2021QGOpt}
and to MPO-based circuit compression~\cite{Le2025}. The second is the Riemannian trust region~\cite{Absil2007,Absil2008}, a second-order method that has been used for circuit
compression with exact~\cite{Kotil2024} and MPO-based~\cite{Le2026} cost functions. The third is the local polar update sweep, introduced in~\cite{Evenbly2009}
and used for circuit compression in 1D~\cite{Causer2024} and quasi-1D~\cite{Gibbs2025}. Note that the local sweep algorithm updates each gate immediately throughout the iteration, in contrast with the more standard gradient-based Riemannian optimisers that calculate every gradient component and only then update the full circuit configuration globally. This means that Corollary~\ref{cor:layer} and Proposition~\ref{prop:cycling} do not apply to this algorithm in the same way. We will see the consequence of this in Section~\ref{sec:optimisers}.
Details of the algorithm implementations are in Appendix~\ref{app:optimisers}.

\begin{algorithm}[H]
\caption{BP cost-and-gradient oracle: $\hat f$, $\nabla \hat f$}
\label{alg:oracle}
\begin{algorithmic}[1]
\Require $\{\tilde U_{\le j}\}_{j = 1}^L$, $U$
\State $U_{>L} \gets U$
\State $m \gets$ BP from scratch on $\Tr(\tilde U_{\le L}^\dagger U_{>L})$ until the mean message infidelity is below tolerance
\State $\hat T \gets$ Bethe estimate~\eqref{eq: Bethe free energy approx}
\For{layer $j = L, \dots, 1$}
    \For{each gate $V_i$ in layer $j$, on the edge $e = (u, w)$} \Comment{Corollary~\ref{cor:layer}}
        \State $\hat R_i \gets$ contract the tensors of $U_{>j}$, $\tilde U_{\le j}^\dagger$ at $u, w$ with the messages entering from edges $\neq e$, trace legs closed by $\delta$
        \State $\hat R_i \gets \hat R_i\, \hat T / \Tr \hat R_i$ \Comment{fix the phase and scale of the messages}
        \State $[\nabla \hat f]_i \gets -2\, \hat R_i (V_i^\dagger)^{-1} / \hat T$ \Comment{Proposition~\ref{prop:gradient}}
    \EndFor
    \If{$j > 1$}
        \State $U_{>j-1} \gets \tilde U_j^\dagger U_{>j}$, truncated to $\chi$
        \State cycle the messages (Proposition~\ref{prop:cycling})
    \EndIf
\EndFor
\State \Return $\hat f = -\log(|\hat T|^2/4^n)$, $\nabla \hat f$
\end{algorithmic}
\end{algorithm}

% =====================================================================
\section{Results: compressing 2D Hamiltonian simulation}
\label{sec:hamiltonian-simulation}

Fig.~\ref{fig:cnot-vs-n} summarises the main demonstration of the algorithm: time evolution operator circuits for the Ising and XXZ models 
are reduced in CNOT depth by $\sim 45 \%$ and $\sim 25 \%$ respectively relative to second-order Trotter circuits for up to a $10\times 10$ qubit square grid in each.

\paragraph{Models and initialisation.}
We study two models on $n_x \times n_x$ grids with open boundary conditions. The first is the Ising model
\begin{equation}
    H_{\text{Ising}} = -J \sum_{\langle i,j\rangle} X_i X_j - h_x \sum_j X_j - h_z \sum_j Z_j,
\end{equation}
with $J = 1$, $h_x = 0.1$ and $h_z = 3.04$, close to the critical point of the 2D transverse-field Ising model~\cite{Blote2002}. The second is the XXZ model
\begin{equation}
    H_{\text{XXZ}} = -J \sum_{\langle i,j\rangle} \left(X_i X_j + Y_i Y_j\right) - J_z \sum_{\langle i,j\rangle} Z_i Z_j,
\end{equation}
with $J = 1$ and $J_z = 0.5$. We use second-order Trotter circuits~\cite{Suzuki1991}, where $U^{(2)}_k(t)$ denotes $k$ Trotter steps and for fixed $t$, $e^{-iHt} = U^{(2)}_k(t) + \mathcal O(k^{-2})$~\cite{Childs2021}.
On the square lattice the edges split into four colour classes of disjoint edges, so $U^{(2)}_k(t)$ has $L = 6k + 1$ layers. We write $U_k = U^{(2)}_k(t)$ when $t$ is fixed. For the Ising model we compress to $t = 0.5$, with the target $U = U_{25}$. For XXZ we compress to
$t = 0.25$, with the target $U = U_{10}$. In both cases, we initialise the ansatz as the Trotter circuit $U_2$, a circuit of $L = 13$ layers, and then optimise
every gate as a general two-qubit unitary.

\paragraph{Error measures and compression.}
We measure the error $\epsilon$ of~\eqref{eq: phase removed error} in two ways. The BP error estimate
\begin{equation}
    \hat \epsilon (\tilde U, U) = \frac{\sqrt{\lVert \tilde U \rVert_F^2 + \lVert U\rVert_F^2 - 2|\hat T|}}{\lVert U \rVert_F}
\end{equation}
computes every norm and trace by BP on TNOs of bond dimension $\chi$, and is available on every grid. On grids up to $5\times 5$ we also estimate the exact error with state vectors. For $M$ Haar-random states $|r_m\rangle$, each evolved gate by gate,
\begin{equation}
    \check c = \frac{1}{M} \sum_{m = 1}^{M} \langle \tilde U r_m | U r_m\rangle, \qquad \check \epsilon = \sqrt{\max(2 - 2|\check c|, 0)},
\end{equation}
$\check c$ giving an unbiased estimate of $\Tr(\tilde U^\dagger U)/2^n$~\cite{Hutchinson1989}. The reference error $\check \epsilon$ is distinguished from the exact error $\epsilon$ because of the sampling uncertainty, 
but for simplicity in the rest of this section we will write this state-vector error as $\epsilon$ since we will take $M$ large enough for the statistical noise to be negligible.

An optimised circuit is only useful if it is shallower than a Trotter circuit of the same error. We want to estimate compression continuously so we fit the Trotter errors to the law
\begin{equation}
    \epsilon(U_k, U_K) \approx c\left(k^{-p} - K^{-p}\right),
    \label{eq:trotter-law}
\end{equation}
where $K$ is the number of steps of the target, then extract the Trotter depth with equivalent error to our optimised circuit.
We quote CNOT depth rather than Trotter depth in Fig.~\ref{fig:cnot-vs-n} to maintain a fair comparison between models.
The optimised gates are general two-qubit unitaries and need three CNOTs each~\cite{Vidal2004,Vatan2004}, as do the XXZ Trotter gates,
whereas the Ising Trotter gates need only two~\cite{Shende2004} and this is reflected in the compression estimates.

\paragraph{Settings.}
All tensor network computations use \textbf{ITensors.jl}~\cite{Fishman2022} and \textbf{TensorNetworkQuantumSimulator.jl}~\cite{TNQS,Rudolph2026}. All BP runs stop at a mean message infidelity of $10^{-8}$ or after $25$ sweeps.
The trust-region method starts from $\Delta_0 = 0.1$ with $\bar \Delta = 1$, uses at most $10$ truncated conjugate gradient iterations, and stops after $10$ outer iterations. ADAM uses
$\alpha = 3\times 10^{-3}$ (Ising model) and $\alpha = 10^{-3}$ (XXZ model), informed by a scan on the $4 \times 4$ grid. ADAM and the local update sweep run until a fixed time budget per grid is spent.\footnote{Optimisers can overrun the time budget if the final iteration starts close to the end of the time limit.}

\subsection{Scalable compression}
\label{sec:scaling}

\begin{figure}[H]
    \centering
    \raisebox{-0.5\height}{\includegraphics[width=0.5\linewidth]{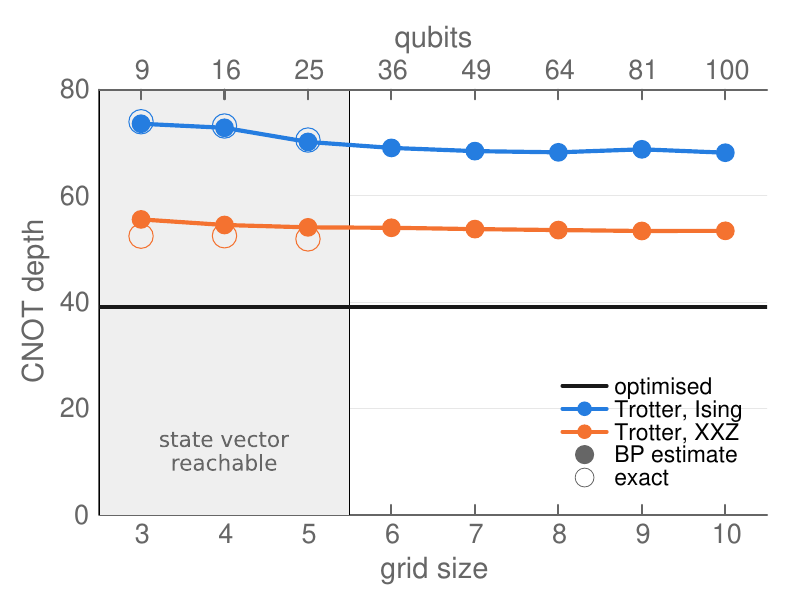}}%
    \hfill
    \raisebox{-0.5\height}{\includegraphics[width=0.45\linewidth]{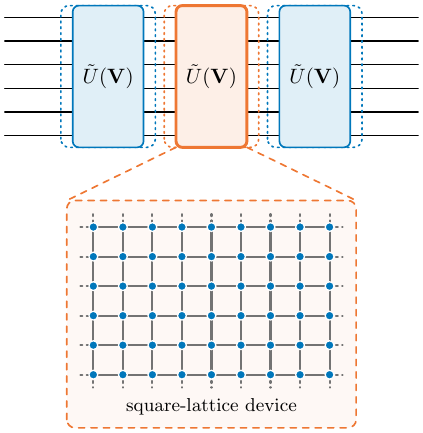}}
    \caption{\textbf{Left:} CNOT depth against grid size $n_x$ (number of qubits $n_x^2$ on the top axis). The black line is the optimised circuit, CNOT depth $39$ for both models. Coloured lines are the fitted CNOT depth of the second-order
    Trotter circuit with the same error as the optimised circuit, for the Ising model at $\chi = 12$ (blue) and XXZ at $\chi = 16$ (orange). Filled markers use $\hat \epsilon $
    and open markers the exact error, which is available only in the shaded region $n_x \le 5$.
    \textbf{Right:} the compressed circuit stacks. Time runs left to right and each wire is a qubit. A longer evolution is a sequence of copies of the same compressed
    block $\tilde U(\mathbf V)$. The wider dotted outline around each block marks the deeper Trotter block it replaces. Each block (highlighted) is a shallow circuit of two-qubit gates on the nearest-neighbour
    couplers of a square-lattice device, so it is optimised once and then applied multiple times.}
    \label{fig:cnot-vs-n}
\end{figure}

The BP estimate of circuit compression relative to second-order Trotterisation is preserved while scaling to large system sizes (Fig.~\ref{fig:cnot-vs-n}).
With all circuits initialised at $U_2$, we run the trust-region optimiser with the BP cost-and-gradient oracle subroutine to minimise the error relative to a more accurate and deeper Trotter 
circuit. After decreasing $\hat \epsilon$ with 10 trust-region iterations, the depth of a Trotter circuit with equivalent error can then be considered directly compressed into the fixed depth ($39$ CNOT depth)
ansatz. The Ising model and XXZ final circuit errors on $10\times 10$ were rescored at $\chi = 16$ and $\chi = 20$ relative to $\chi = 12$ and $\chi = 16$ respectively, changing the BP error by less than 
$0.5\%$ in both cases.

For the Ising model, Fig.~\ref{fig:cnot-vs-n} shows that the Trotter circuit with the same error as the optimised circuit has a fitted CNOT depth of approximately $74$ on $3 \times 3$ and $68$ on $10 \times 10$, a $100$-qubit system, so the optimised circuit is $47\%$ to $43\%$ shallower.
For XXZ the equivalent Trotter depth is approximately $56$ on $3\times 3$ and $53$ on $10 \times 10$, so the optimised circuit is $30\%$ to $27\%$ shallower.
The saving barely changes with $n$, despite the number of trust-region iterations remaining fixed. In the small scale regime where the exact error is available, we also plot the exact 
equivalent Trotter depth from the Trotter error model using state vectors. For the Ising model, the BP estimate of the equivalent Trotter depth agrees with the exact value to well within the accuracy
of the power-law Trotter model.
For XXZ, BP overestimates it, still leaving the meaningful improvement of $25$--$26\%$ on $3\times 3$ to $5\times 5$. 
Section~\ref{sec:bp-validity} expands on the accuracy of BP in more detail.

\subsection{BP validity}
\label{sec:bp-validity}

\begin{figure}[H]
    \centering
    \includegraphics[width=1.0\linewidth]{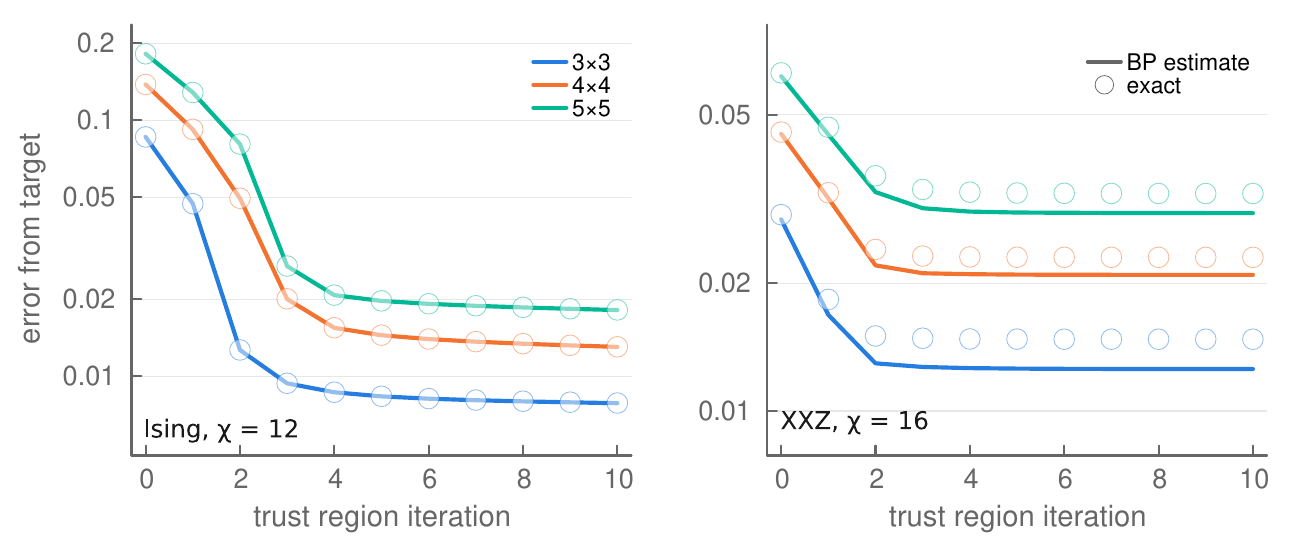}
    \caption{Error from the target against trust-region iteration on $3\times 3$, $4 \times 4$ and $5 \times 5$ grids. \textbf{Left:} Ising model at $\chi = 12$. \textbf{Right:} XXZ at $\chi = 16$.
    Lines are $\hat \epsilon $ and circles of the same colour are the exact error, computed from full matrices on $3\times 3$ and with state vectors on $4 \times 4$ and $5\times 5$.}
    \label{fig:bp-validity}
\end{figure}

The optimiser relies on steps chosen from $\hat f$ and $\nabla \hat f$ alone also reducing the exact error.
Figure~\ref{fig:bp-validity} tests this on the grids where the exact error is available.
For the Ising model at $\chi = 12$, the BP error visually matches the exact error at every iteration on every grid. 
However, for XXZ at $\chi = 16$, BP underestimates the final error somewhat on the same grids.
BP ignores correlations around loops in the lattice, and the XXZ time evolution generates these correlations more quickly than the Ising model.
The key identification in both models, however, is that the exact error never increases in any of the $10$ trust-region steps on any grid, despite the optimisation only knowing about the BP proxy. 
The BP gradient is therefore giving descent directions of the exact cost. BP steers the optimisation correctly even where it is a biased estimate, 
and the only cost of the bias is the overestimate of the XXZ compression in Section~\ref{sec:scaling}.

% ---------------------------------------------------------------------
\subsection{Optimisers}
\label{sec:optimisers}
\begin{figure}[H]
    \centering
    \includegraphics[width=1.0\linewidth]{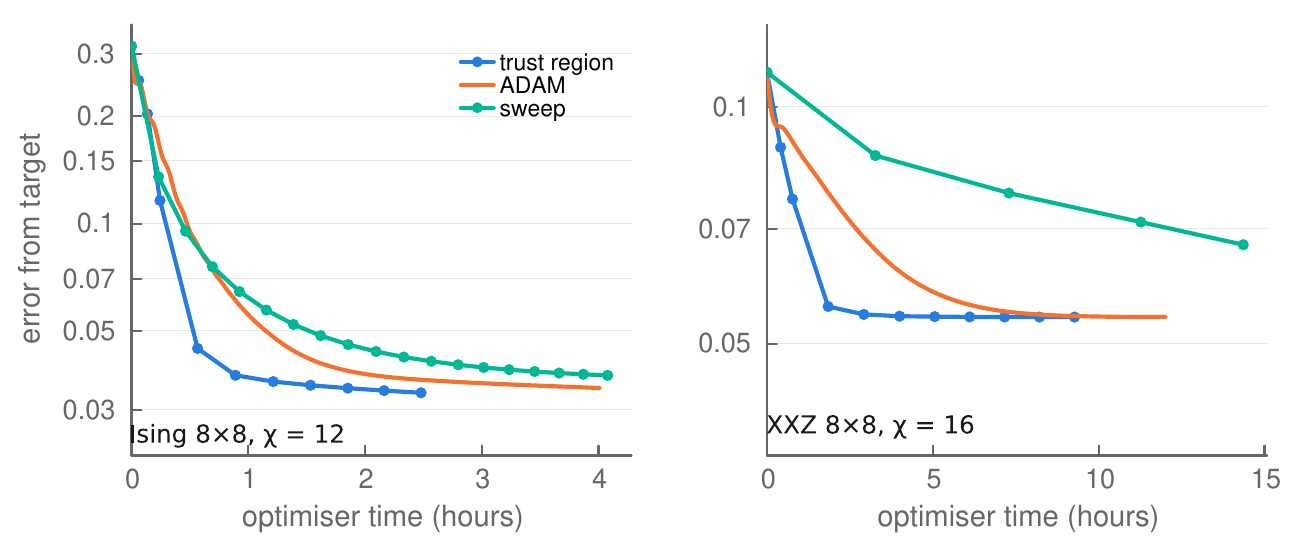}
    \caption{BP error $\hat \epsilon$ from the target against optimiser time on an $8 \times 8$ grid, for trust region, ADAM and the local sweep.
    \textbf{Left:} Ising model at $\chi = 12$. \textbf{Right:} XXZ at $\chi = 16$.
    ADAM is drawn as a line without markers because there are about $250$ iterations.}
    \label{fig:optimisers}
\end{figure}

The BP cost-and-gradient oracle drops into a variety of manifold optimisers. So far we have used only the second-order trust-region optimiser to show that the algorithm scales to large grids
and that BP gives useful descent directions for the exact error. However, the cost function and gradient computation are not constrained to one manifold optimisation algorithm. 
In Fig.~\ref{fig:optimisers} we plot the error versus optimiser time for trust-region, ADAM and the local sweep for the Ising model and XXZ on an $8 \times 8$ grid.
Note the degradation of the performance of the local sweep algorithm for the increased bond dimension of $\chi = 16$ 
for XXZ. The additional BP convergence runs that Corollary~\ref{cor:layer} and Proposition~\ref{prop:cycling} circumvent for gradient-based optimisers such as ADAM and trust region dominate the resource overhead 
leading to far fewer iterations being possible for the local sweep. Without these two advancements, each ADAM iteration would be similar in cost to a 
single local sweep iteration and trust region (requiring up to $21$ oracle calls per iteration) would be extremely expensive at scale. However, the analytic translations of the BP fixed point within the gradient routine allow for around $70$ ADAM iterations for every 
sweep iteration in the XXZ case.

% ---------------------------------------------------------------------
\subsection{MPO representation error scaling}
\label{sec:mpo-comparison}

The same targets stored as MPOs cannot resolve the optimisation at scale.
\begin{figure}[H]
    \centering
    \includegraphics[width=1.0\linewidth]{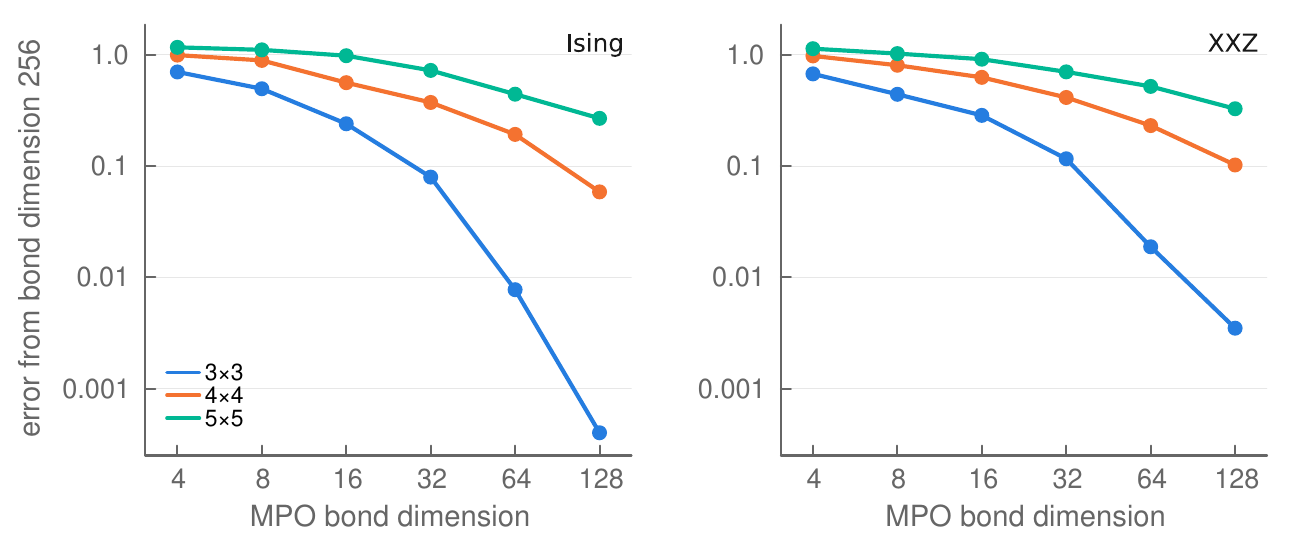}
    \caption{Truncation error of the target stored as a column-snake MPO against bond dimension $\chi$, measured against a $\chi = 256$ reference, on $3\times 3$, $4 \times 4$ and $5\times 5$ grids.
    \textbf{Left:} Ising target $U_{25}$ at $t = 0.5$. \textbf{Right:} XXZ target $U_{10}$ at $t = 0.25$.}
    \label{fig:mpo-truncation}
\end{figure}

We store both targets of Fig.~\ref{fig:cnot-vs-n}, the Ising model $U_{25}$ at $t = 0.5$ and the XXZ $U_{10}$ at $t = 0.25$, as MPOs, with the qubits ordered in a column snake, 
so that almost every horizontal gate of the lattice is long range. Figure~\ref{fig:mpo-truncation}
shows their truncation error against bond dimension. 
For the Ising model at $\chi = 64$ the error against a $\chi = 256$ reference is $7.7 \times 10^{-3}$ on $3 \times 3$, $0.19$ on $4 \times 4$ and $0.44$ on $5 \times 5$,
and for XXZ it is $1.9 \times 10^{-2}$, $0.23$ and $0.52$. 
Already at $5 \times 5$, the 1D MPO would require a prohibitively large bond dimension to resolve the cost function with sufficient accuracy and increasing the grid 
size further would make it completely infeasible.

% =====================================================================
\section{Discussion and outlook}
\label{sec:conclusion}
We have shown that BP can be used to construct a general bridge from the 1D, MPO-based circuit compression literature to 2D-native circuit compression algorithms.
To accomplish this, we developed the ``BP cost-and-gradient oracle'' that fits directly into many existing manifold optimisation algorithms \cite{Absil2008,Boumal2023}. 
To circumvent the limiting factor of a prohibitive number of BP iterations in order to make this efficient and scalable, we used Proposition~\ref{prop:gradient} and Proposition~\ref{prop:cycling} to essentially translate a single BP fixed point throughout each layer of the circuit ansatz so that the gradient component of every gate in the variational circuit stems from only a single ``from scratch'' BP fixed-point convergence.

With this, we demonstrated the algorithm by compressing the time evolution operators of the 2D Ising and XXZ models on $3\times 3$--$10\times 10$ square grids by $\sim 45\%$ and $\sim 25\%$ respectively relative to second-order Trotter circuits. Through these experiments, we also showed that BP gives meaningful descent directions on the exact cost function for up to $5\times 5$ grids, where state-vector simulation was possible. The 2D nearest-neighbour spin systems were taken as recognisable and interpretable benchmarks to highlight the efficiency of the algorithm, but the process is not limited to spin Hamiltonian simulation. More generally, any circuit shallow enough, or with low enough operator entanglement, to be held as a TNO of modest bond dimension can serve as the target, and the BP estimates of cost and gradient can be used to optimise a shallower ansatz. 

The closest existing work is the 2D circuit compression based on Pauli propagation from \cite{DAnna2025}. The circuit error-based cost function is approximated there using the Pauli propagation framework targeting the regime where there is limited Pauli spreading -- overlapping with, but not equivalent to the low entanglement regime that we target here, meaning this is complementary to that existing work.

The main limitation here is that BP errors and compression values are estimates and are not exact. To mitigate this, we could add cluster corrections~\cite{Chertkov2006,Evenbly2026,Gray2026,Midha2025} to the final error estimates where some rigorous results have been established under loop-decay conditions \cite{Midha2026}. Also, since the Pauli propagation work mentioned above also lacks tight error bounds due to Pauli truncation in the error calculation, in certain regimes of both limited entanglement and limited Pauli spreading, agreement between the two techniques on the final circuit cost could increase confidence in the precision of the estimate.

\section*{Acknowledgements}
The authors would like to thank S. Zhuk and M. de Leeuw for helpful discussions.
The diagrammatic figures were created using GraphTikZ.jl (\url{https://github.com/mtfishman/GraphTikZ.jl}).
% =====================================================================
\appendix

\section{Proof of Proposition~\ref{prop:gradient}}
\label{app:proofs}

\begin{proof}
Since $\hat T = \mathcal T(\{A_v(\mathbf V)\}, m_\star(\mathbf V))$, by the chain rule we have,
\begin{equation}
    \frac{\mathrm d \hat T}{\mathrm d \bar V_i}
    = \frac{\partial \mathcal T}{\partial \bar V_i}\bigg|_{m = m_\star}
    \;+\; \sum_k \frac{\partial \mathcal T}{\partial m_k}\bigg|_{m = m_\star}\,\frac{\mathrm d m_{\star,k}}{\mathrm d \bar V_i} .
\end{equation}
Write $\mathcal T = \prod_v Z_v \big/ \prod_{(v,v')} Z_{vv'}$, with $Z_v = \big(\prod_{w\in\mathcal N_v} m_{w\to v}\big) A_v$ and $Z_{vv'} = m_{v\to v'}\,m_{v'\to v}$. Each message enters linearly in one vertex factor (numerator) and one edge factor (denominator)
and is never conjugated.
For $m_k = m_{u\to v}$, let $\tilde m_{v\to u} := \big(\prod_{w\in\mathcal N_v\setminus u} m_{w\to v}\big) A_v$, so $Z_v = m_{u\to v}\tilde m_{v\to u}$ and $Z_{uv} = m_{u\to v}m_{v\to u}$. Then
\begin{equation}
    \frac{\partial \log \mathcal T}{\partial m_{u\to v}} = \frac{\tilde m_{v\to u}}{Z_v} - \frac{m_{v\to u}}{Z_{uv}}.
    \label{eq:prop1-logT}
\end{equation}
At the fixed point $\tilde m_{v\to u} = \lambda\, m_{v\to u}$, so $Z_v = \lambda Z_{uv}$ and the two terms in~\eqref{eq:prop1-logT} cancel. Hence $\partial_{m_k}\log\mathcal T = 0$, so $\partial_{m_k}\mathcal T = 0$ for every message, and the sum in~\eqref{eq:prop1-chain} vanishes, leaving 
\begin{equation}
    \frac{\mathrm d \hat T}{\mathrm d \bar V_i} = \frac{\partial \mathcal T}{\partial \bar V_i}\bigg|_{m = m_\star} =: \hat E_i. 
\end{equation}
The same argument with $V_i$ in place of $\bar V_i$ gives $\mathrm d\hat T/\mathrm dV_i = 0$, since $A_v$ depends on $V_i$ only through $V_i^\dagger$ and the message term vanishes identically, so $\hat T$, like $T$, depends only on $\bar V_i$.
Therefore $ [\nabla \hat f]_i =( -2 / \hat T )\, \mathrm d \hat T / \mathrm d \bar{V}_i = -2\hat E_i/\hat T.$
\end{proof}

\section{Gradient in terms of the reduced operator}
\label{app:edge}

\begin{lemma}[BP reduced operator]
\label{lem:edge}
Let $m_\star$ be a BP fixed point, and let the gate $V_i$ of layer $j$ act on the edge $e = (u, w)$, with $V_i^\dagger$ absorbed into the tensors $A_u, A_w$ without truncation.
Let $\tilde R_i$ be the two-site contraction of Fig.~\ref{fig:reduced-operator} and $\hat R_i = \tilde R_i\,\hat T/\Tr\tilde R_i$ its rescaling. Then, with $\hat E_i = \partial\mathcal T/\partial\bar V_i|_{m=m_\star}$,
\begin{equation}
    \hat R_i = \hat E_i V_i^\dagger .
\end{equation}
\end{lemma}

\begin{proof}
Use the notation of the proof of Proposition~\ref{prop:gradient}. Treat all messages in the planar network as column vectors on the bond indices, contracted without conjugation, $x^{\mathsf T} y = \sum_k x_k y_k$, and write
\begin{equation}
    a := \tilde m_{u\to w}, \qquad b := \tilde m_{w\to u},
\end{equation}
the messages contracted through $A_u$ and $A_w$ to $e$. With the messages held fixed, $a$ and $b$ are the only quantities that depend on $V_i$ through the site tensors,
 and closing the four open legs of $\tilde R_i$ gives $\Tr\tilde R_i = a^{\mathsf T} b$.

Separating the factors that contain $A_u$ or $A_w$ gives $\mathcal T = C\,Z_u Z_w/Z_e$, where $C$ does not depend on $\bar V_i$.
Since $Z_u = m_{w\to u}^{\mathsf T} a$, $Z_w = m_{u\to w}^{\mathsf T} b$ and $Z_e = m_{u\to w}^{\mathsf T} m_{w\to u}$,
\begin{equation}
    \frac{Z_u Z_w}{Z_e} = a^{\mathsf T} P\, b, \qquad P := \frac{m_{w\to u}\, m_{u\to w}^{\mathsf T}}{m_{u\to w}^{\mathsf T} m_{w\to u}},
    \qquad\text{so}\qquad
    \frac{Z_u Z_w}{Z_e} - \Tr\tilde R_i = a^{\mathsf T}(P - 1)\, b .
    \label{eq:edge-diff}
\end{equation}
$P$ is a projector with $P\,m_{w\to u} = m_{w\to u}$ and $m_{u\to w}^{\mathsf T} P = m_{u\to w}^{\mathsf T}$. At the fixed point $a \propto m_{u\to w}$ and $b \propto m_{w\to u}$, so
\begin{equation}
    a^{\mathsf T}(P-1) = 0, \qquad (P-1)\,b = 0 \quad \text{at the fixed point}.
    \label{eq:edge-kill}
\end{equation}
The right-hand side of~\eqref{eq:edge-diff} is therefore zero at the fixed point, so $\hat T = C\,\Tr\tilde R_i$. Differentiating both sides of~\eqref{eq:edge-diff} with respect to $\bar V_i$,
with the messages (including $P$ and $C$) held fixed, then evaluating at the fixed point gives
\begin{equation}
    \frac{\partial}{\partial\bar V_i}\frac{Z_u Z_w}{Z_e} - \frac{\partial\Tr\tilde R_i}{\partial\bar V_i}
    = \Big(\frac{\partial a}{\partial\bar V_i}\Big)^{\mathsf T}(P-1)\,b + a^{\mathsf T}(P-1)\,\frac{\partial b}{\partial\bar V_i} = 0
\end{equation}
using~\eqref{eq:edge-kill}, so $\hat E_i = C\,\partial\Tr\tilde R_i/\partial\bar V_i$.

At the fixed point we have $C = \hat T/\Tr\tilde R_i$, so
\begin{equation}
    \hat E_i V_i^\dagger = \frac{\hat T}{\Tr\tilde R_i}\,\frac{\partial\Tr\tilde R_i}{\partial\bar V_i}\,V_i^\dagger .
\end{equation}
In Fig.~\ref{fig:reduced-operator}, $V_i^\dagger$ is the last factor of $\tilde U_{\le j}^\dagger$ on $e$, so $\tilde R_i = \tilde E_i V_i^\dagger$, where $\tilde E_i$ is some operator independent of $\bar V_i$.
This means $\partial\Tr\tilde R_i/\partial\bar V_i = \tilde E_i$. Differentiating removes $V_i^\dagger$ and multiplying by $V_i^\dagger$ puts it back, so $(\partial\Tr\tilde R_i/\partial\bar V_i)\,V_i^\dagger = \tilde R_i$. Hence $\hat E_i V_i^\dagger = \tilde R_i\,\hat T/\Tr\tilde R_i = \hat R_i$.
\end{proof}

\section{Same oracle for state preparation}
\label{sec:state-prep}

The same oracle applies to state preparation. Given an initial TNS $|\phi\rangle$, usually a product state, and a target TNS $|v\rangle$, we look for a circuit with $\tilde U(\mathbf V)|\phi\rangle \approx |v\rangle$.
With $|\tilde v\rangle = \tilde U(\mathbf V)|\phi\rangle$, the cost function is
\begin{equation}
    f_{\text{s}}(\mathbf V) = -\log\!\left(\frac{|\langle \tilde v | v\rangle|^2}{\langle v|v\rangle \langle \phi|\phi\rangle}\right),
    \label{eq:state-cost}
\end{equation}
which is zero exactly when $|\tilde v\rangle \propto |v\rangle$. The norms are computed once by BP. The overlap splits at every layer as in~\eqref{eq:trace-split},
$\langle \tilde v|v\rangle = \langle \tilde v_j | w_j\rangle$ with $|\tilde v_j\rangle = \tilde U_{\le j}|\phi\rangle$ and $|w_j\rangle = \tilde U_{j+1}^\dagger \cdots \tilde U_L^\dagger|v\rangle$.
The reduced operator is $R_i = \Tr_{\bar e}(|w_j\rangle\langle\tilde v_j|) = E_i V_i^\dagger$, contracted from the two vertices of $e$ and their incoming messages with no $\delta$ tensors, since a
state has no input legs, so there are no legs to trace. The gradient is $[\nabla \hat f_{\text{s}}]_i = -2\hat E_i / \hat T$ with $\hat T$ the BP overlap. Propositions~\ref{prop:gradient} and~\ref{prop:cycling} carry over
unchanged, and so do the optimisers of Appendix~\ref{app:optimisers}.

Operators stack and states do not. A compressed operator $\tilde U \approx e^{-iHt}$ can be stacked: $m$ copies approximate $e^{-iHmt}$, with error at most $m$ times larger,
at the same fractional saving in CNOT depth over a Trotter circuit with the same number of steps per block. A state preparation circuit is tied to its initial state and cannot be
stacked, and the target $|v\rangle$ has to be stored as a PEPS at the final time. This is why the main results are for operators. 

\section{Optimiser details}
\label{app:optimisers}

The three optimisers are standard methods. Their only access to the problem is the oracle of Definition~\ref{def:oracle}.
ADAM and the trust region use its output $(\hat f, \nabla \hat f)$. The local sweep uses the reduced operators $\hat R_i$ computed inside it.
Table~\ref{tab:optimisers} lists what each one uses and what one iteration costs.

\begin{table}[H]
    \centering
    \begin{tabular}{lll}
        \toprule
        optimiser & uses & oracle calls per iteration \\
        \midrule
        ADAM & $\hat f$, $\nabla \hat f$ & $1$ \\
        trust region & $\hat f$, $\nabla \hat f$, Hessian action via finite differences & $1 + 2$ per tCG step \\
        sweep & $\hat R_i$ & $N$ BP reconvergences \\
        \bottomrule
    \end{tabular}
    \caption{What each optimiser uses from the oracle.}
    \label{tab:optimisers}
\end{table}

\subsection{Manifold preliminaries}
\label{sec:manifold}

The gates live on the product manifold $\mathcal M = \mathcal U(4)^{\times N}$, embedded in $(\mathbb C^{4\times 4})^{\times N}$ with the metric
$\langle \eta, \xi \rangle_{\mathbf V} = \sum_i \Re\Tr(\eta_i^\dagger \xi_i)$~\cite{Edelman1998,Boumal2023}.
The main difference from optimisation in a Euclidean space is the manifold constraint: every gate must remain unitary.
Update directions must therefore preserve the constraint to first order (they lie in the tangent space), and each updated point must be pulled back exactly onto the manifold (a retraction).
A direction $\mathbf Z$ is projected onto the tangent space $T_{\mathbf V}\mathcal M$ by $P_\mathbf V (\mathbf Z)$,
an update is pulled back onto $\mathcal M$ by the polar retraction $\operatorname{Retr}_{\mathbf V}(\eta)$~\cite{AbsilMalick2012}, and the Riemannian gradient is the projected Euclidean gradient:
\begin{equation}
    [P_\mathbf V (\mathbf Z)]_i = Z_i - V_i \operatorname{sym}(V_i^\dagger Z_i), \qquad
    [\operatorname{Retr}_{\mathbf V}(\eta)]_i = \operatorname{polar}(V_i + \eta_i), \qquad
    \operatorname{grad} \hat f(\mathbf V) = P_{\mathbf V}\big(\nabla \hat f(\mathbf V)\big),
\end{equation}
with $\operatorname{sym}(A) = \tfrac12(A + A^\dagger)$ and $\operatorname{polar}(A) = Y X^\dagger$ for $A = Y\Sigma X^\dagger$.

\subsection{Riemannian ADAM}
\label{sec:first-order}

As in~\cite{Luchnikov2021NJP,Luchnikov2021QGOpt,Le2025}, we use a first-order ADAM optimiser~\cite{Kingma2015} adapted to the manifold~\cite{Becigneul2019}.
Let $\mathbf G_t = \operatorname{grad} \hat f(\mathbf V_t)$ be the Riemannian gradient at iteration $t$. The moments are
\begin{align}
    \mu_t &= P_{\mathbf V_t}\big(\beta_1 \mu_{t-1} + (1-\beta_1)\,\mathbf G_t\big), \\
    \nu_{t,k} &= \beta_2 \nu_{t-1,k} + (1-\beta_2)\,\big\|[\mathbf G_t]_k\big\|_F^2 \quad \text{for each gate } V_k,
\end{align}
with decay rates $\beta_1, \beta_2 \in [0, 1)$ and $\mu_0 = 0$, $\nu_0 = 0$. Here $\mu_t \in T_{\mathbf V_t}\mathcal M$, and $\nu_t$ holds one scalar per gate.
The old momentum $\mu_{t-1}$ lies in the tangent space at $\mathbf V_{t-1}$, not at $\mathbf V_t$. The projection $P_{\mathbf V_t}$ moves it to the new tangent space, which is the
projection-based vector transport of~\cite{Becigneul2019,Absil2008}.
Bias correction gives $\check \mu_t = \mu_t/(1-\beta_1^t)$ and $\check \nu_t = \nu_t/(1-\beta_2^t)$. Each iteration updates
\begin{equation}
    \mathbf V_{t+1} = \operatorname{Retr}_{\mathbf V_t}\big(-\alpha\, \check \mu_t / (\sqrt{\check \nu_t} + \delta)\big),
\end{equation}
with the division gate by gate. Here $\alpha > 0$ is a real scalar learning rate and $\delta > 0$ is a small constant that prevents division by zero.
The second moment is one scalar per gate rather than one per matrix element, so the step of each gate is a rescaled tangent vector and stays in the tangent space.
Each iteration costs one oracle call. Algorithm~\ref{alg:first-order-riemannanian} lists the full loop.

\begin{algorithm}[H]
\caption{Riemannian ADAM}
\label{alg:first-order-riemannanian}
\begin{algorithmic}[1]
    \Require Initial $\mathbf V$, target $U$
    \State $\mu_0 \gets \mathbf 0$, $\nu_0 \gets 0$
    \For{$t = 1, \dots,$ max iterations}
        \State $\{\tilde U_{\le j}\}_{j = 1}^L \gets$ apply the layers one by one to $\mathbb{I}$
        \State $\hat f(\mathbf V)$,  $\nabla \hat f(\mathbf V) \gets$ Algorithm~\ref{alg:oracle}
        \State $\mathbf G_t \gets P_{\mathbf V} (\nabla \hat f(\mathbf V))$
        \If{$\lVert\mathbf G_t\rVert < \text{tolerance}$}
            \State \Return $\mathbf V$
        \EndIf
        \State $\mu_t \gets P_{\mathbf V} (\beta_1 \mu_{t - 1} + (1 - \beta_1) \mathbf G_t)$ \Comment{The projection transports the old momentum}
        \State $\nu_{t,k} \gets \beta_2 \nu_{t - 1,k} + (1 - \beta_2)\lVert[\mathbf G_t]_k\rVert^2$ for each gate $k$
        \State $\check \mu_t \gets \mu_t / (1 - \beta_1^t)$
        \State $\check \nu_t \gets \nu_t / (1 - \beta_2^t)$
        \State $\mathbf V \gets \operatorname{Retr}_{\mathbf V}(\xi)$, with $\xi_k = - \alpha [\check \mu_t]_k / (\sqrt{\check \nu_{t,k}} + \delta)$
    \EndFor
\end{algorithmic}
\end{algorithm}

\subsection{Riemannian trust region}
\label{sec:second-order}

The Riemannian trust-region meta-algorithm~\cite{Absil2007,Absil2008} is a standard tool for minimising a given cost
function $f(x_k)$, where $x_k$ is subject to a manifold constraint, given the ability to compute
$\operatorname{grad} f(x_k)$ and apply an approximation to the Hessian, $H_k [\eta]$. It has been used for circuit compression in~\cite{Kotil2024,Le2026}. The algorithm builds a quadratic model of the
pullback $f \circ \operatorname{Retr}_{x_k}$ on the tangent space at the current iterate $x_k$,
\begin{equation}
    q_k(\eta) = f(x_k) + \langle g_k, \eta \rangle_{x_k} + \frac{1}{2}\langle \eta, H_k[\eta] \rangle_{x_k}, \qquad g_k = \operatorname{grad} f(x_k).
    \label{eq:so-model}
\end{equation}
The optimisation is then reduced to the sub-problem
\begin{equation}
    \min_{\eta \in T_{x_k}\mathcal M} q_k(\eta) \quad \text{subject to} \quad \lVert \eta \rVert \le \Delta_k,
    \label{eq:so-subproblem}
\end{equation}
where $\Delta_k$ is the size of the trust region (i.e. the region where the quadratic model is sufficiently
accurate to be useful).
The solution $\eta_k$ gives a candidate step $x_k^{+} = \operatorname{Retr}_{x_k}(\eta_k)$. The
trust-region radius $\Delta_k$ matters here. If $\Delta_k$ is too large, the model is not
accurate over the step. If $\Delta_k$ is too small, the steps are too tentative and
progress is slow. We decide whether to accept the candidate using the ratio of actual to
predicted decrease~\cite{Nocedal2006},
\begin{equation}
    \rho_k = \frac{f(x_k) - f(x_k^{+})}{q_k(0) - q_k(\eta_k)} .
    \label{eq:so-rho}
\end{equation}
If $\rho_k < \tfrac14$, the model is poor and the trust region is shrunk. If
$\rho_k > \tfrac34$ and the step reached the boundary $\lVert \eta_k \rVert = \Delta_k$, the
model is accurate and the radius was limiting progress, so the trust region is enlarged
up to a maximum $\bar\Delta$. Otherwise the radius is kept. The step is accepted whenever
$\rho_k > \rho'$ for a fixed $\rho' \in [0, \tfrac14)$.

\paragraph{Applied to the BP cost.}
We take $f = \hat f$, with $\operatorname{grad} \hat f$ from the oracle and $H_k$ the Riemannian Hessian action
\begin{equation}
    \operatorname{Hess} \hat f(\mathbf V)[\eta] = P_{\mathbf V}\!\left( D\nabla \hat f(\mathbf V)[\eta] - \left(\eta_i \operatorname{sym}\!\left(V_i^\dagger [\nabla \hat f(\mathbf V)]_i\right)\right)_{i=1}^{N} \right),
    \label{eq:hessian}
\end{equation}
derived below. We approximate the directional derivative by a central finite difference of the oracle gradient with step $h > 0$,
\begin{equation}
    D\nabla \hat f(\mathbf V)[\eta] \approx \frac{\lVert \eta \rVert}{2h} \left( \nabla \hat f\!\left(\mathbf V + h \tfrac{\eta}{\lVert \eta \rVert}\right) - \nabla \hat f\!\left(\mathbf V - h \tfrac{\eta}{\lVert \eta \rVert}\right) \right).
    \label{eq:grad-fd}
\end{equation}
By Proposition~\ref{prop:gradient}, $\nabla \hat f$ is the exact gradient of $\hat f$ (up to truncation error), so~\eqref{eq:grad-fd} is an $\mathcal O(h^2)$ approximation of the Hessian of the
same function that the ratio~\eqref{eq:so-rho} evaluates. The points $\mathbf V \pm h\,\eta/\lVert\eta\rVert$ are not unitary, which~\eqref{eq:bp-egrad-env} allows. Each Hessian action costs two
oracle calls, and each step of the truncated conjugate gradient (tCG) solver~\cite{Steihaug1983,Toint1981} for the sub-problem costs one Hessian action.
Algorithm~\ref{alg:second-order-riemannanian} lists the full loop.

\begin{algorithm}[H]
\caption{Riemannian trust region}
\label{alg:second-order-riemannanian}
\begin{algorithmic}[1]
    \Require $\mathbf V$, $U$
    \State $\{\tilde U_{\le j}\}_{j = 1}^L \gets$ apply the layers one by one to $\mathbb{I}$
    \State $\Delta \gets \Delta_0$
    \State $\hat f(\mathbf V)$,  $\nabla \hat f(\mathbf V) \gets$ Algorithm~\ref{alg:oracle}
    \For{$i = 1, \dots,$ max iterations}
        \State $\operatorname{grad} \hat f (\mathbf V) \gets P_{\mathbf V} (\nabla \hat f(\mathbf V))$
        \If{$\lVert\operatorname{grad} \hat f (\mathbf{V})\rVert < \text{tolerance}$}
            \State \Return $\mathbf V$
        \EndIf
        \State $\eta, \operatorname{Hess} \hat f(\mathbf V)[\eta] \gets $ Solve local quadratic model within $\Delta$ by tCG
        \State $\mathbf{V}^+ \gets \operatorname{Retr}_{\mathbf V} (\eta)$
        \State $\hat f (\mathbf{V}^+), \nabla \hat f(\mathbf V^+) \gets$ Algorithm~\ref{alg:oracle}
        \State $\rho \gets (\hat f (\mathbf{V}) - \hat f (\mathbf{V}^+))/(-\langle \operatorname{grad} \hat f (\mathbf{V}), \eta \rangle_{\mathbf V} - \tfrac{1}{2}
        \langle \eta,  \operatorname{Hess}\hat f(\mathbf V)[\eta] \rangle_{\mathbf V})$
        \State $\Delta \gets$ Change $\Delta$ based on $\rho$
        \If{ $\rho > \rho'$}
            \State $\mathbf V \gets \mathbf V^+$ \Comment{Keep $\hat f(\mathbf V^+)$ and $\nabla \hat f(\mathbf V^+)$}
        \EndIf
    \EndFor
\end{algorithmic}
\end{algorithm}

\paragraph{Truncated conjugate gradients.}
The sub-problem~\eqref{eq:so-subproblem} is solved approximately with the
truncated conjugate gradient (tCG) method. For brevity we write $g = g_k$, $H = H_k$ and
$\Delta = \Delta_k$, and all inner products are $\langle \cdot, \cdot \rangle_{x_k}$. The
gradient of the model is $g + H[\eta]$. With no trust-region constraint and $H$ positive
definite, the solution would be $\eta_\star = -H^{-1} g$. However, we want to avoid
inverting a potentially large Hessian, and we must respect the trust-region constraint.

We initialise $\eta_0 = 0$, $r_0 = g$ and $d_0 = -g$. Then for $j = 0, 1, \dots$ we
compute one Hessian action $H[d_j]$ and check the curvature
$\kappa_j = \langle d_j, H[d_j] \rangle$. There are two cases:
\begin{itemize}
    \item If $\kappa_j \le 0$, the model is unbounded below along $d_j$. We move as far as possible in that direction, finding $\tau > 0$ such that $\lVert \eta_j + \tau d_j \rVert = \Delta$, and \emph{immediately return $\eta_\star = \eta_j + \tau d_j$}.
    \item If $\kappa_j > 0$, we take the ordinary conjugate gradient step $\alpha_j = \langle r_j, r_j \rangle / \kappa_j$ and $\tilde\eta_{j+1} = \eta_j + \alpha_j d_j$. This step could leave the trust region. If $\lVert \tilde\eta_{j+1} \rVert \ge \Delta$, we again find $\tau > 0$ such that $\lVert \eta_j + \tau d_j \rVert = \Delta$ and return $\eta_\star = \eta_j + \tau d_j$.
\end{itemize}
The boundary step $\tau$ is the positive root of a scalar quadratic,
\begin{equation}
    \tau = \frac{-\langle \eta_j, d_j \rangle + \sqrt{\langle \eta_j, d_j \rangle^2 + \lVert d_j \rVert^2 \left(\Delta^2 - \lVert \eta_j \rVert^2\right)}}{\lVert d_j \rVert^2}.
\end{equation}
The search continues only when $\lVert \tilde\eta_{j+1} \rVert < \Delta$. In that case
we set $\eta_{j+1} = \tilde\eta_{j+1}$ and update the residual with the Hessian action
we already have, $r_{j+1} = r_j + \alpha_j H[d_j]$. We stop if
$\lVert r_{j+1} \rVert \le \gamma \lVert g \rVert$ for a fixed tolerance $\gamma \in (0, 1)$.
Otherwise we continue with
\begin{equation}
    d_{j+1} = -r_{j+1} + \frac{\langle r_{j+1}, r_{j+1} \rangle}{\langle r_j, r_j \rangle} d_j .
\end{equation}
Each tCG iteration therefore needs exactly one Hessian action. If we track $H[\eta_j]$
alongside $\eta_j$, using the same Hessian actions, the predicted decrease
$q_k(0) - q_k(\eta_k) = -\langle g, \eta_k \rangle - \tfrac12 \langle \eta_k, H[\eta_k] \rangle$
in~\eqref{eq:so-rho} needs no extra Hessian action. Note here that if we start at $g_k = 0$,
then the algorithm will return $\eta = 0$, even if the Hessian has negative curvature directions
that could still decrease the cost. Our implementation does not test for this case.

\paragraph{Hessian action.}
Here we derive~\eqref{eq:hessian}. $\mathcal M$ is an embedded submanifold of $(\mathbb C^{4\times4})^{\times N}$
with the induced metric, so its Riemannian Hessian is the projected directional derivative of the Riemannian gradient~\cite[Sec.~5.5]{Absil2008}, \cite{Absil2013}
\begin{equation}
    \operatorname{Hess} \hat f(\mathbf V)[\eta] = P_{\mathbf V}\!\left( D \operatorname{grad} \hat f(\mathbf V)[\eta] \right), \qquad
    \left[\operatorname{grad} \hat f(\mathbf V)\right]_i = G_i - V_i \operatorname{sym}\!\left(V_i^\dagger G_i\right),
\end{equation}
where $G_i = [\nabla \hat f(\mathbf V)]_i$. Every term is gate-local, so we work with one component $i$ and drop the index.
Differentiating along $\eta$ with the product rule gives
\begin{equation}
    D \operatorname{grad} \hat f(\mathbf V)[\eta] = DG[\eta] - \eta \operatorname{sym}\!\left(V^\dagger G\right) - V\, D\!\left[\operatorname{sym}\!\left(V^\dagger G\right)\right]\![\eta].
\end{equation}
The last term has the form $V S$ with $S$ Hermitian, because the derivative of a Hermitian-valued function is Hermitian.
The projection removes every such term, since
\begin{equation}
    P_V(VS) = VS - V \operatorname{sym}(V^\dagger V S) = VS - VS = 0 .
\end{equation}
Only the first two terms survive, which is~\eqref{eq:hessian}
\begin{equation}
    \operatorname{Hess} \hat f(\mathbf V)[\eta] = P_{\mathbf V}\!\left( D\nabla \hat f(\mathbf V)[\eta] - \left(\eta_i \operatorname{sym}\!\left(V_i^\dagger G_i\right)\right)_{i=1}^{N} \right).
\end{equation}
The second term is a correction from the curvature of $\mathcal M$ and costs nothing beyond the gradient we already hold.
The first term is the only new quantity. It is the derivative of the Euclidean gradient in the ambient space,
so it is well defined as long as $\nabla \hat f$ can be evaluated at non-unitary points near $\mathbf V$, which the BP gradient algorithm allows.

\subsection{Local polar sweep}
\label{sec:sweep}
The local sweep is a different kind of optimiser. Instead of following the gradient, it replaces each gate by its locally optimal value, and it needs a slight modification of the oracle.
It uses only the reduced operators, and replaces one gate at a time by
\begin{equation}
    V_i \gets \operatorname{polar}(\hat R_i)\, V_i ,
    \qquad\text{where}\qquad
    \operatorname{polar}(\hat R_i) = Y_i X_i^\dagger
    \quad\text{for}\quad \hat R_i = Y_i \Sigma_i X_i^\dagger .
\end{equation}
Here $Y_i$ and $X_i^\dagger$ come from the singular value decomposition of $\hat R_i$, and every other gate is held fixed. This is the environment-based polar update~\cite{Evenbly2009}, used for circuit compression in~\cite{Causer2024,Gibbs2025}, lifted directly to 2D. Because the messages depend on $V_i$,
$\hat T$ is not linear in $V_i$. With the messages held fixed and $V_i$ varying, $\hat T$ is approximated to first order by $\Tr(V^\dagger_i \hat E_i)$. The polar factor $\operatorname{polar}(\hat E_i) = \operatorname{polar}(\hat R_i) V_i$ maximises $\Re\Tr(V^\dagger \hat E_i)$ over $\mathcal U(4)$ (shown below),
that is, it maximises the linearisation of $\Re\,\hat T$. 
The gates within a layer share an environment, so after every gate update the layer is rebuilt and BP is converged again, warm-started
from the previous messages. Proposition~\ref{prop:cycling} does not hold within the sweep, because each move between layers also carries the update of the last gate of the layer. The cycled
messages are then no longer the exact fixed point, but they are still a good starting point, and BP converges from them in a few sweeps. The cost of the sweep is a warm-started BP reconvergence per gate (rather than per layer),
which explains its increased overhead in Section~\ref{sec:hamiltonian-simulation}. Algorithm~\ref{alg:sweep} lists the full loop.

\paragraph{Polar optimality.}
With all other gates and the messages fixed, the trace is $\Tr(V^\dagger E)$, linear in $V^\dagger$, where $E$ is the environment of the gate.
Writing $E = W \Sigma X^\dagger$ in its singular value decomposition,
\begin{equation}
    \Re\Tr(V^\dagger E) = \Re\Tr\!\left(X^\dagger V^\dagger W \, \Sigma\right)
    = \sum_k \sigma_k \Re\big(X^\dagger V^\dagger W\big)_{kk}
    \;\leq\; \sum_k \sigma_k ,
\end{equation}
since $X^\dagger V^\dagger W$ is unitary and its diagonal entries have modulus at most one. The bound is attained if and only if $X^\dagger V^\dagger W = I$, i.e.\ by the unitary polar factor
$V^\star = W X^\dagger =: \operatorname{polar}(E)$~\cite{Schonemann1966}. 

\begin{algorithm}[H]
\caption{Local polar sweep}
\label{alg:sweep}
\begin{algorithmic}[1]
\Require $U$, $\tilde U(\mathbf V)$
\For{$s = 1, \dots,$ max iterations}
    \For{$j = L, L-1, \dots, 1$}
        \For{each gate $V_i$ in layer $j$}
            \State Rebuild $\tilde U_{\le j}$ with the current gates of layer $j$
            \State Converge BP on $\Tr(\tilde U_{\le j}^\dagger U_{>j})$, warm-started from the previous messages
            \State $\hat R_i \gets$ lines 6--7 of Algorithm~\ref{alg:oracle}
            \State $V_i \gets \text{polar}(\hat R_i)\, V_i$
        \EndFor
        \State combine layer $j$ into the target side: $U_{>j-1} \gets \tilde U_j^{\dagger} U_{>j}$
    \EndFor
    \For{$j = 1, 2, \dots, L$} \Comment{upward sweep}
        \State update layer $j$ as above, using $U_{>j}$ stored on the way down
    \EndFor
    \State rebuild $U_{>L} \gets U$ from the original target
\EndFor
\end{algorithmic}
\end{algorithm}

\bibliographystyle{unsrturl}
\bibliography{references}

\end{document}